\documentclass[aps,pre,reprint,superscriptaddress]{revtex4-2}

\usepackage{graphicx}
\usepackage{amsmath,amssymb}
\usepackage{bm}
\usepackage{url}
\usepackage{xcolor}
\usepackage[caption=false]{subfig}
\usepackage{hyperref}

\newcommand{\nnhat}{\mathbf{\hat{n}}}
\newcommand{\rr}{\mathbf{r}}
\newcommand{\VV}{\mathbf{V}}
\newcommand{\PP}{\mathbf{P}}
\newcommand{\ff}{\mathbf{f}}
\newcommand{\jj}{\mathbf{j}}

\newcommand{\FF}{\mathbf{F}}
\newcommand{\XX}{\mathbf{X}}
\newcommand{\uu}{\mathbf{u}}
\newcommand{\mm}{\mathbf{m}}

\newcommand{\barpsi}{\bar{\psi}}

\newcommand{\qq}{\bm{q}}
\newcommand{\LLambda}{\bm{\Lambda}}
\newcommand{\ee}{\mathrm{e}}
\newcommand{\ii}{\mathrm{i}}
\newcommand{\kT}{k_{B}T}
\newcommand{\psieq}{\psi_{eq}}
\newcommand{\avg}[1]{\left\langle #1 \right\rangle}
\newcommand{\Ft}[1]{\mathcal{F}\!\left[#1\right]}

\newcommand{\Rd}{R_{d}}            
\newcommand{\Rds}{R_{d}^{*}}       
\newcommand{\Ads}{A_{d}^{*}}       
\newcommand{\Gd}{\Gamma_{d}}       
\newcommand{\Geff}{\Gamma_{\!e\!f\!f}} 
\newcommand{\Dd}{D_{d}}            
\newcommand{\Np}{N_{p}}
\newcommand{\phipeff}{\phi_{p}^{\,d}}  

\newcommand{\Pap}{P^{\prime}_{AP}} 
\newcommand{\Dap}{\Dd^{\,ap}}      

\begin{document}

\title{Transport of a droplet enclosing active particles}
\author{Javier Diaz}
\affiliation{Departament de F\'isica de la Mat\`eria Condensada, Universitat de Barcelona, Mart\'i i Franqu\'es 1, 08028 Barcelona, Spain}
\affiliation{Universitat de Barcelona Institute of Complex Systems (UBICS), Universitat de Barcelona, 08028 Barcelona, Spain}
\author{Carles Calero}
\affiliation{Departament de F\'isica de la Mat\`eria Condensada, Universitat de Barcelona, Mart\'i i Franqu\'es 1, 08028 Barcelona, Spain}
\affiliation{Universitat de Barcelona Institute of Complex Systems (UBICS), Universitat de Barcelona, 08028 Barcelona, Spain}
\author{Ignacio Pagonabarraga}
\affiliation{Departament de F\'isica de la Mat\`eria Condensada, Universitat de Barcelona, Mart\'i i Franqu\'es 1, 08028 Barcelona, Spain}
\affiliation{Universitat de Barcelona Institute of Complex Systems (UBICS), Universitat de Barcelona, 08028 Barcelona, Spain}

\begin{abstract}
    Active particles enclosed by a droplet exert forces on its soft boundary and can thereby modify both its shape and its transport. We use a hybrid phase-field and active Brownian particle model, without explicit hydrodynamic flows, to investigate how these forces are transmitted to the droplet. We first establish the passive reference and show how the diffusion of a Model B droplet depends on its friction. This provides the basis for understanding the dependence of the composite droplet diffusion on the number of enclosed particles. We then analyse the transport regimes of droplets containing apolar active particles, from weakly deformed droplets to strongly distorted and fragmented ones. In the weak-deformation regime, we derive a prediction for the enhanced diffusivity that agrees quantitatively with simulations. Finally, we introduce Vicsek-like alignment between the enclosed particles and show that their collective polarization drives persistent droplet motion. The resulting motion can be mapped onto that of an effective active Brownian particle (ABP), with a drift velocity, persistence time, and long-time diffusivity determined by the dynamics of the enclosed particles. Our results connect the microscopic activity and alignment of the particles to the transport of the composite droplet.
\end{abstract}


\maketitle
\section{Introduction}
\label{sec:intro}

Active particles (APs) consume energy from the environment to perform work, often resulting in directed motion.
This means that systems composed of APs are out of equilibrium at the level of their constituent agents, leading to emergent collective behavior such as motility-induced phase separation (MIPS), where self-propelled particles aggregate due to their persistent motion and steric repulsion~\citep{fily_athermal_2012,redner_structure_2013,cates_motility-induced_2015}.
Much of the emergent behavior of APs has been successfully captured by relatively simple models such as active Brownian particles (ABPs) for MIPS or the Vicsek model~\citep{vicsek_novel_1995} for aligning and propelling agents.
Under confinement, APs often display additional complex behavior.
For instance, APs tend to accumulate at solid walls due to the persistence of their motion~\citep{elgeti_run-and-tumble_2015,fily_dynamics_2014}.
Additionally, APs can display collective motion such as vortices inside confining geometries~\citep{vutukuri_active_2020}.
Beyond solid confinement, soft walls introduce additional energy scales which can compete with active ones, leading, for example, to re-entrant behavior in MIPS~\citep{knippenberg_motility-induced_2024}.

APs enclosed by a membrane provide a setting in which to study the coupling between active stresses and deformable confinement.
Simulations have shown that particles confined in flexible vesicles accumulate near interfaces and generate localized deformations~\citep{paoluzzi_shape_2016}.
The swim pressure of enclosed APs can drive shape transitions in three-dimensional vesicles~\citep{li_shape_2019}, while experiments with self-propelled Janus particles in giant lipid vesicles have reported tether-like protrusions and large deformations~\citep{vutukuri_active_2020}.
Bacteria have also been shown to enhance membrane fluctuations at low wave numbers~\citep{takatori_active_2020}, and to deform lipid vesicles into flagellated swimmers, converting internal activity into persistent locomotion of the container~\citep{le_nagard_encapsulated_2022}.
More recently, simulations of ABPs enclosed by a flexible ring have reported deformation and enhanced motion of the composite object~\citep{kumar2026shape}.
These studies establish that active particles can deform soft containers and, in some cases, set them into motion.

Studies of liquid droplets enclosing APs have mostly focused on the role of hydrodynamic flows generated by the internal particles and their relation with the droplet dynamics.
Simulations of active microswimmers showed that the collective flow generated by the swimmers can couple to the droplet, leading to propulsion, which is determined by the swimmer type~\citep{huang_active_2020}.
Experiments with dense suspensions of bacteria similarly showed propulsion of the droplet due to the enclosed bacteria~\citep{ramos_bacteria_2020}.
Quincke rollers confined inside a quasi-two-dimensional deformable droplet were found to self-organize into a vortex; spontaneous symmetry breaking of the vortex generated droplet self-propulsion and strong nonequilibrium shape fluctuations~\citep{kokot_spontaneous_2022}.
Hydrodynamic theory has been used to study a single off-center particle confined in a deformable droplet: the offset breaks the symmetry of the flow and excites both droplet deformation modes and translational motion, with the resulting dynamics depending sensitively on the particle's hydrodynamic singularity and on interfacial properties~\citep{kawakami_migration_2025}.

Here we study how active particles affect the transport of liquid--liquid droplets.
We use a dry model, without explicit hydrodynamic flows, to isolate the contribution of the forces exerted by the particles on the interface.
The analysis is not restricted to an undeformed or rigid droplet: we characterize the morphology and transport over a range of activities, including regimes with substantial deformation and fragmentation.
In parallel, we use the rigid-droplet limit to derive analytical predictions for the weak-deformation regime.
This combination allows us to distinguish the transport regimes found in the full model from the simpler force-balance mechanisms that can be isolated analytically.
We first establish the passive friction that controls the reference droplet mobility; we then determine how apolar activity changes its diffusion and how polar alignment generates persistent motion.

\section{Model}
\label{sec:model}

We consider a hybrid system composed of $\Np$ APs with positions $\rr_i$ and orientation $\theta_i$ for the $i$th particle, immersed in a binary mixture (BM).
The BM is described by an order parameter $\psi(\rr,t)=\phi_A(\rr,t)-\phi_B(\rr,t)$, defined as the local concentration difference between species A and B, $\phi_A(\rr,t)$ and $\phi_B(\rr,t)$, respectively.

In order to derive consistent forces and chemical potentials, we consider a free energy description of the system with three contributions, $F = F_{BM} + F_{cpl} + F_{pp}$, corresponding to the BM, the particle-field coupling, and the particle-particle interaction, respectively.

The free energy of the BM is a standard polynomial Ginzburg--Landau free energy with an interfacial penalty,
\begin{equation}
    F_{BM} = \int d\rr~\left[
    -\frac{1}{2} \tau \psi^2 +\frac{1}{4} u \psi^4
    +\frac{1}{2} \kappa (\nabla \psi)^2
    \right],
    \label{eq:F.BM}
\end{equation}
where $\tau\propto \chi - \chi_c$ sets the Flory--Huggins scale of the BM with respect to its critical point, $u$ is the quartic stiffness setting the equilibrium value of the order parameter, $\psieq=\sqrt{\tau/u}$, and $\kappa$ controls the interfacial width $\ell_{int}=\sqrt{\kappa/\tau}$.
The BM surface tension is $\gamma_{AB}= \frac{2\sqrt{2\kappa\tau^3}}{3u}$~\citep{ohta_equilibrium_1986,bray_theory_2002}.

The coupling free energy~\citep{diaz_hybrid_2022} is a simple harmonic penalty on APs located away from their preferred affinity $\psi_0$,
\begin{equation}
    F_{cpl} = \sum_{i=1}^{\Np} c \int d\rr~ \psi_c(|\rr-\rr_i|) \left[ \psi-\psi_0  \right]^2,
    \label{eq:F.cpl}
\end{equation}
where $c$ sets the coupling scale and $\psi_c$ is a kernel function~\citep{tanaka_simulation_2000}, $\psi_c(r<R)=\exp\left[1-\frac{1}{1-(r/R)^2} \right]$, $\psi_c(r\geq R)=0$, with $R$ the AP radius.

For the particle-particle interaction we select a pairwise additive contribution,
$F_{pp} = \sum_{i<j} U(r_{ij})$, with a purely repulsive harmonic potential that acts only between overlapping particles,
\begin{equation}
    U(r_{ij}) = \frac{1}{2}\,\varepsilon\left(\sigma-r_{ij}\right)^2 
    \label{eq:F.pp}
\end{equation}
for $r_{ij}<\sigma$ and zero otherwise, where $\sigma=2R$ is the AP diameter and interaction cutoff, and $\varepsilon$ is the repulsion stiffness.

The BM follows Model B dynamics~\citep{hohenberg_theory_1977,bray_theory_2002}, written as the divergence of a current to preserve mass conservation,
\begin{equation}
    \frac{\partial \psi}{\partial t} = -\nabla\cdot\jj,
    \qquad
    \jj = -M\nabla\!\left( \frac{\delta F}{\delta \psi} \right) -\LLambda(\rr,t),
    \label{eq:Cahn.dim}
\end{equation}
where $M$ is a mobility parameter, assumed to be constant and independent of density, and $\LLambda$ is a stochastic flux with zero mean obeying the fluctuation--dissipation theorem,
\begin{equation}
    \avg{\Lambda_{\alpha}(\rr,t)\,\Lambda_{\beta}(\rr',t')} =
    2\kT M\,\delta_{\alpha\beta}\,\delta(\rr-\rr')\,\delta(t-t')
    .\label{eq:modelB.flucdis}
\end{equation}
Model B ensures that the average value of the order parameter, $\barpsi=V^{-1}\int d\rr\, \psi(\rr,t)$, is conserved over time, where $V$ is the total volume (area in 2D) of the system.
In this work, the initial morphology of the field $\psi$ is always chosen as an isotropic disk of radius $\Rd$.
We note that selecting $\Rd$ also selects $\barpsi$ and vice versa.

The APs follow a generalized active Brownian particle (ABP) model with an additional force due to the presence of the field,
\begin{subequations}
\begin{align}
    \frac{d\rr_i}{dt} &= v_a \nnhat_i + (\ff_i^{cpl}+\ff_i^{pp})/\gamma_t + \sqrt{2D_t}\, \xi_{t}(t),
    \label{eq:brown.t.dim}\\
    \frac{d\theta_i}{dt} &=
    \mm_i/\gamma_r +
    \sqrt{2D_r}\, \xi_{r} (t),
    \label{eq:brown.r.dim}
\end{align}
\end{subequations}
where the forces acting on the particles due to particle-particle repulsion and particle-field coupling are $\ff_i^{pp}=-\nabla_iF_{pp}$ and $\ff_i^{cpl}=-\nabla_iF_{cpl}$, respectively.
The translational and rotational diffusion coefficients of the particles are
$D_t=\kT/\gamma_t$ and $D_r=\kT/\gamma_r$, respectively, where $\kT$ is the thermal energy.
For spherical particles both are related by the Einstein--Stokes relation as $D_t=\sigma^2D_r/3$.
In Eq.~\eqref{eq:brown.r.dim} we introduce an unspecified torque acting on the particle's rotational degree of freedom.
It is set to zero (apolar particles) throughout this work except in Sec.~\ref{sec:vicsek} (polar particles), where we introduce a Vicsek-like~\citep{vicsek_novel_1995} alignment between APs.

In this work, we focus on two-dimensional systems.
Eqs.~\eqref{eq:Cahn.dim}, \eqref{eq:brown.t.dim}, and \eqref{eq:brown.r.dim} can be made dimensionless leading to a set of dimensionless parameters. 
The most relevant parameter to quantify the degree of activity is the P\'eclet number
\begin{equation}
    Pe \equiv \frac{v_a}{\sigma D_r},
    \label{eq:Pe}
\end{equation}
which compares the rotational diffusion time $D_r^{-1}$ with the time it takes for an AP to self-propel its own diameter, $\sigma/v_a$.
The surface fraction of APs enclosed by the droplet is
\begin{equation}
    \phipeff \equiv
    \Np \left( \frac{R}{\Rd} \right)^2,
    \label{eq:phip.drop}
\end{equation}
which is more relevant than the bare overall surface fraction in the whole system, since it quantifies the impact of APs within the droplet itself.


\subsection{Simulation details and parameters}

Eq.~\eqref{eq:Cahn.dim} is solved using a cell-dynamics stencil for improved isotropy of the droplet shape~\citep{oono_computationally_1987,oono_study_1988}.
The Brownian dynamics Eqs.~\eqref{eq:brown.t.dim} and \eqref{eq:brown.r.dim} are integrated with a forward Euler scheme.
The grid spacing is $\delta x=1$ and the time step is $\delta t=0.0816$.
Throughout this work all quantities are given in simulation units: lengths in units of the grid spacing $\delta x$, and times as $t=n\,\delta t$, with $n$ the number of integration steps.

We choose standard Model B parameters $\tau=0.35$, $u=0.5$, $\kappa=1.0$, $M=1.0$.
Typical ABP parameters are chosen as $\kT=0.05$, $\gamma_t=1.078$, $\gamma_r=4.152$, with a slightly larger particle radius, $R=1.7$, so that particles span several grid points and spurious discretization effects are avoided.
Particles are chosen to be completely selective towards the minority phase, $\psi_0=\psieq$, with a moderate interaction strength $c=1$.
Particle-particle overlap is opposed by a repulsion strength $\varepsilon=10.0$.

\subsection{Observables}

\textbf{Droplet centroid and MSD.} The primary observable of this paper is the droplet center-of-mass displacement. The centroid $\XX(t)$ is the geometric centroid of the thresholded field, i.e., of the set of nodes with local minority fraction $\psi/\psieq>\psi_{th}$ where the threshold is chosen as $\psi_{th}=0.8$. 
From $\XX(t)$ the time-averaged mean squared displacement is calculated as
\begin{equation}
    \mathrm{MSD}(\Delta t) = \avg{\left[\XX(t+\Delta t)-\XX(t)\right]^2}_{t}.
    \label{eq:msd}
\end{equation}

\textbf{Droplet size and shape.}
The nominal droplet size is set by $\barpsi$.
However, out of equilibrium we calculate the actual droplet size from the area $\Ads$ of the nodes with $\psi/\psieq>\psi_{th}$ and, assuming a circular shape, determine the droplet \textit{radius} as $\Rds=\sqrt{\Ads/\pi}$.
Beyond the droplet size, we quantify the shape of the droplet by calculating the gyration tensor of the same region, obtaining its eigenvalues $I_1\geq I_2$, and defining the anisotropy factor
\begin{equation}
    \alpha = \frac{I_1-I_2}{I_1+I_2},
    \label{eq:alpha}
\end{equation}
so that $\alpha=0$ for a disk and $\alpha\to1$ for an elongated object.

\textbf{Particle polarization.} We measure the AP polarization as
\begin{equation}
    \PP(t) = \frac{1}{\Np}\sum_{i=1}^{\Np}\nnhat_i(t).
    \label{eq:P}
\end{equation}
Since the number of particles in this work is small, the polarization does not vanish in the disordered state: for independent orientations $\avg{|\PP|^{2}}=1/\Np$.
We subtract this contribution to obtain the coherent polarization magnitude
\begin{equation}
    \Pap = \sqrt{\avg{|\PP|^{2}}-1/\Np}\,,
    \label{eq:Pprime}
\end{equation}
which vanishes when the propulsion directions are independent and tends to one when they are aligned.
The polarization autocorrelation function is $C_{PP}(t)= \langle \PP(t)\cdot \PP(0) \rangle / \langle |\PP|^2 \rangle$.
Again, in order to remove the incoherent part we decompose it as
$C_{PP}(t) = (1-f)\,\delta_{t,0} + f\,C_{PP}'(t)$, with $f = {\Pap}^{2}/\avg{|\PP|^{2}}$.
From this we calculate the correlation time as
\begin{equation}
    \tau_P = \int_0^{\infty} dt\, C_{PP}'(t).
    \label{eq:tauP}
\end{equation}
In practice, we integrate $C_{PP}'$ up to a time $t_w\geq6\,\tau_P$, so that the omitted tail is negligible for an exponential decay.

\section{Results}
\label{sec:results}

This section is structured as follows:
in Sec.~\ref{sec:passive-results} we revisit the bare passive droplet, which diffuses due to thermal fluctuations;
in Sec.~\ref{sec:active} we add apolar ABPs inside the droplet and calculate droplet deformations and diffusivity;
finally, in Sec.~\ref{sec:vicsek} we introduce alignment between the APs and calculate both the diffusion and the persistent motion of the droplet.

\subsection{Passive droplet diffusion}
\label{sec:passive-results}
Consider a bare passive droplet without any particle loading, $\Np=0$.
Due to thermal fluctuations, with energy scale $\kT$, the center of mass of the droplet diffuses.
We assume a rigid translation of the droplet center of mass $\XX(t)$ such that $\psi(\rr,t)=\varphi(\rr-\XX(t))$. 
Projecting the stochastic Model B dynamics onto the translation mode of the center of mass, the following effective dynamic equation is obtained (see App.~\ref{app:passive} for the full derivation) for the $i$th component of $\XX$,
\begin{equation}
    \Gd \dot{X}_i = -\frac{\partial F}{\partial X_i} + \xi_i,
\end{equation}
where $\Gd$ is the droplet translational friction, $F$ is the free-energy functional evaluated for the translated droplet profile, and $\xi_i$ satisfies
$\langle \xi_i(t)\xi_j(t')\rangle=2\kT\Gd\delta_{ij}\delta(t-t')$.
The friction is obtained as
\begin{equation}
    \Gd = \frac{1}{MD}\int d^D r\;
    \left[\psi(\rr)-\psi_\infty\right]^2,
\end{equation}
where $\psi_\infty$ is the order parameter in the surrounding phase and $D$ is the spatial dimension. 
For a circular droplet in two dimensions, with an in-out $\psi$ contrast of $2\psieq$ and assuming Einstein relation, $\Dd=\kT/\Gd$, the resulting diffusion coefficient is
\begin{equation}
    \Dd =
    \frac{\kT M}{2\pi \psieq^2\Rd^2}.
    \label{eq:Dd.passive}
\end{equation}
The dependence $\propto\Rd^{-2}$ reflects the diffusive transport of the conserved order parameter; we compare it with Stokes friction in Sec.~\ref{sec:disc.friction}.

This passive result provides the reference friction of the droplet itself.
Once APs are enclosed, the relevant translational friction is that of the composite object, which includes both the droplet contribution and the drag associated with the particles.
Identifying the bare-droplet friction is necessary to determine how the total friction changes with particle number, and to separate this effect from those induced by active propulsion.

\begin{figure*}[htbp]
    \centering

    \subfloat[]{\includegraphics[width=0.32\linewidth]{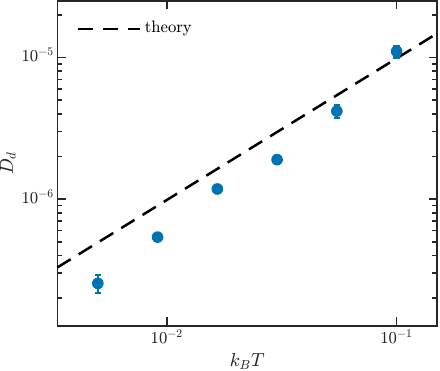}\label{fig:bare.temp}}
    \hfill
    \subfloat[]{\includegraphics[width=0.32\linewidth]{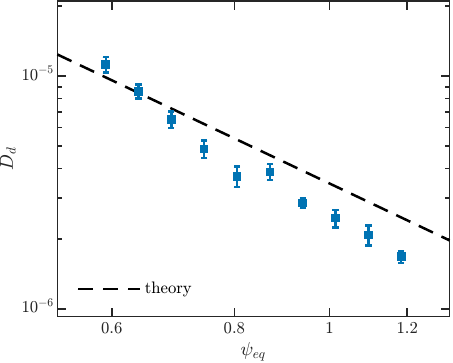}\label{fig:bare.u}}
    \hfill
    \subfloat[]{\includegraphics[width=0.32\linewidth]{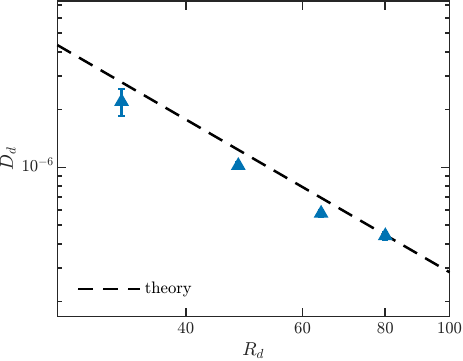}\label{fig:bare.R}}

    \caption{
        Diffusion coefficient of the bare droplet as a function of (a) temperature $\kT$, (b) bulk value of the order parameter $\psieq$, and (c) droplet size $\Rd$. In all cases, simulation data are compared with the theoretical prediction of Eq.~\eqref{eq:Dd.passive}.
    }
    \label{fig:bare_combined}
\end{figure*}

Fig.~\ref{fig:bare_combined} shows the measured bare droplet diffusion coefficient as a function of (a) temperature, (b) bulk order parameter value and (c) droplet size, together with the theoretical curve.
In Fig.~\ref{fig:bare_combined}(a) the temperature $\kT$ is modified through the amplitude of the noise term in Eq.~\eqref{eq:Cahn.dim}, and the data show excellent agreement with the linear prediction without fitting parameters.
Fig.~\ref{fig:bare_combined}(b) shows the diffusion coefficient as a function of $\psieq$, which is modified via the quartic coefficient $u$ in Eq.~\eqref{eq:F.BM}.
Again, the simulation data and the theoretical prediction agree quantitatively.
Finally, Fig.~\ref{fig:bare_combined}(c) shows the bare droplet diffusion coefficient as a function of droplet size; at fixed system size, $\Rd$ is varied via $\barpsi$, and the data agree well with the theoretical dependence $\Rd^{-2}$ for two-dimensional systems.

\subsection{Active Brownian particles enclosed by a droplet}
\label{sec:active}

\subsubsection{Droplet deformations}
\label{sec:morphology-results}

In this section we study the impact that enclosed APs have on droplet transport.
Since APs can modify the morphology of a phase separating BM~\citep{diaz_active_2024} and destabilize its equilibrium, macroscopically phase separated state \citep{diaz_activity-driven_2025}, we first analyze how the BM morphology changes as a function of a surface fraction $\phipeff$ of APs with activity $Pe$.
We consider a droplet with fixed nominal radius $\Rd=24$ in a box of size $L=256$, enclosing three AP loadings: a relatively dilute surface fraction $\phipeff=0.09$, a moderate $\phipeff=0.271$ and a high $\phipeff=0.452$.

\begin{figure*}[htbp]
    \centering
    \subfloat[]{\includegraphics[width=0.32\textwidth]{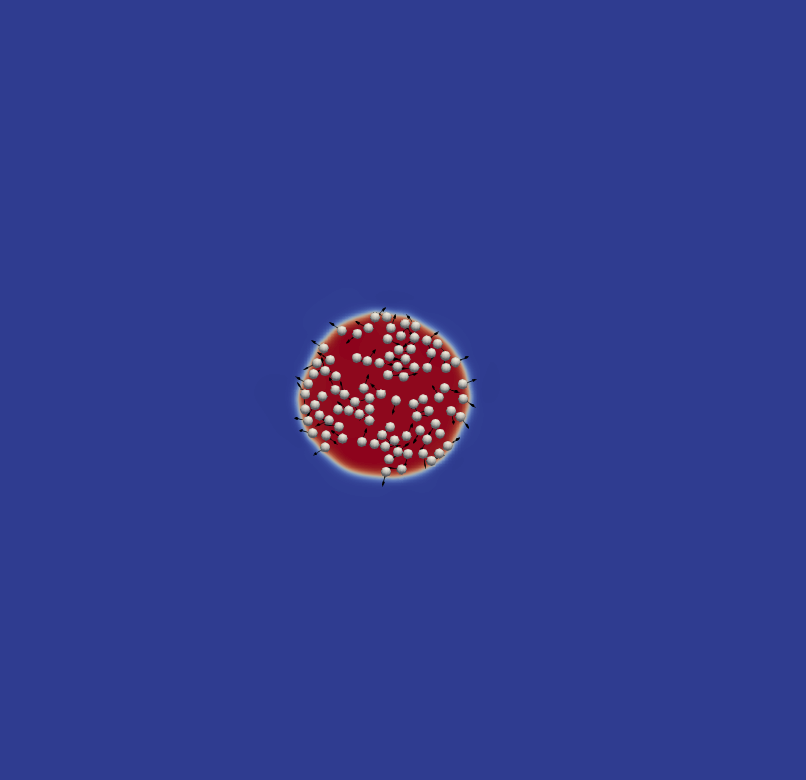}\label{fig:pe_3}}
    \hfill
    \subfloat[]{\includegraphics[width=0.32\textwidth]{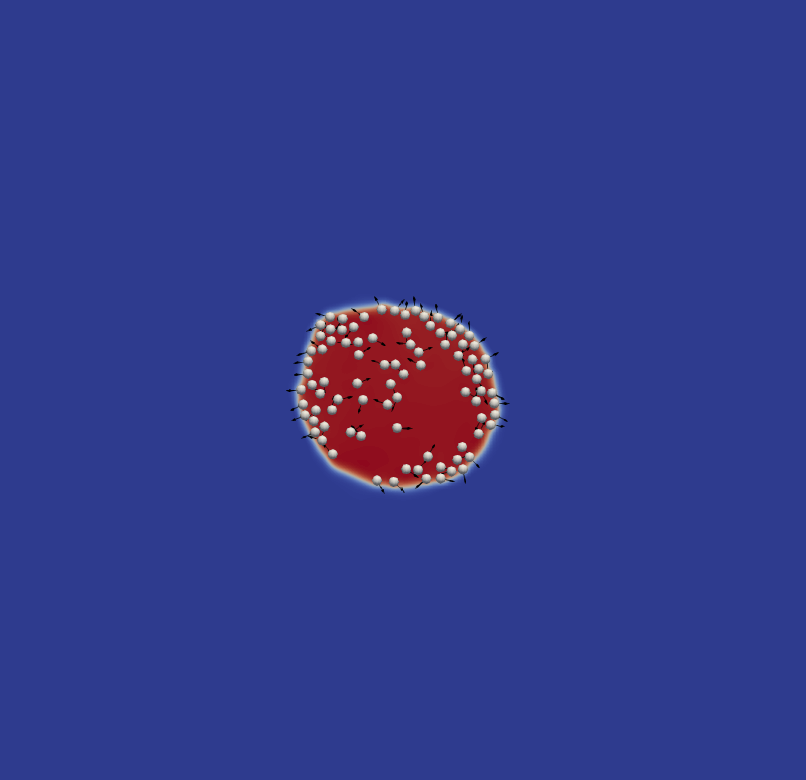}\label{fig:pe_6_2}}
    \hfill
    \subfloat[]{\includegraphics[width=0.32\textwidth]{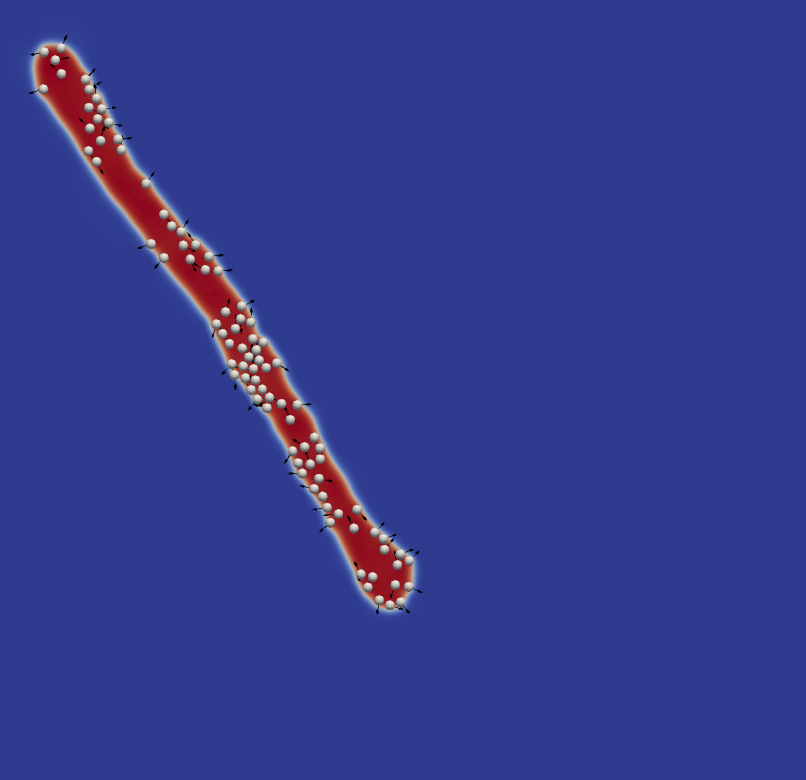}\label{fig:pe_7_5}}
    \caption{Snapshots of simulations at different P\'eclet numbers: (a) $Pe=3$, (b) $Pe=6.2$, and (c) $Pe=7.5$, at the highest loading $\phipeff=0.452$.
    The majority fluid, $\psi<0$, is shown in blue and the minority fluid, $\psi>0$, in red.
    APs are shown as white circles, with the orientation vector shown as a black arrow.
    }
    \label{fig:apolar.snaps}
\end{figure*}

\begin{figure*}[htbp]
    \centering
    \subfloat[]{\includegraphics[width=0.48\textwidth]{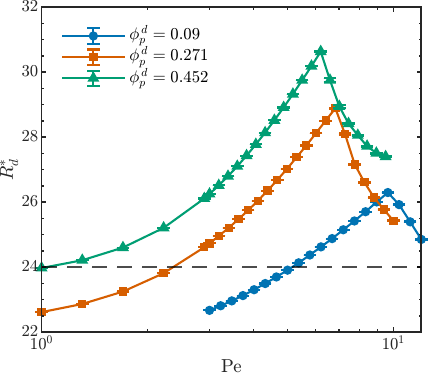}\label{fig:apolar.Rd}}
    \hfill
    \subfloat[]{\includegraphics[width=0.48\textwidth]{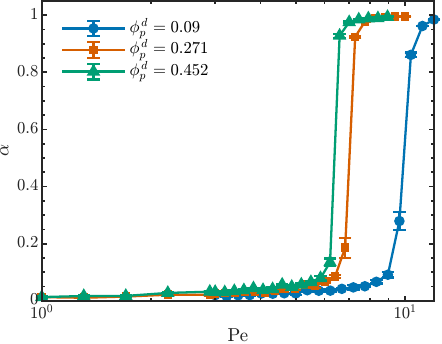}\label{fig:apolar.alpha}}
    \caption{
        (a) Measured droplet radius $\Rds$ and (b) droplet anisotropy $\alpha$ as a function of activity $Pe$, for the three loadings.
        In (a) the droplet swells with activity up to a maximum located at $Pe_c$, beyond which it shrinks; the dashed line marks the nominal radius $\Rd=24$.
        In (b), $\alpha=0$ and $1$ correspond to a disk and an elongated object, respectively; the sharp rise occurs at the same $Pe_c$ as the maximum in (a).
    }
    \label{fig:apolar.shape}
\end{figure*}

We measure the actual droplet radius $\Rds$ as a function of activity, as shown in Fig.~\ref{fig:apolar.Rd}, where the droplet radius first grows monotonically with activity, indicating that APs exert pressure against the enclosing soft walls, which leads to swelling of the droplet.
In Fig.~\ref{fig:apolar.snaps} one can observe both the increase in droplet area with activity, from $Pe=3$ in (a) to $Pe=6.2$ in (b), and the accumulation of APs at the interface in (b) due to their persistence.

As activity increases further, Fig.~\ref{fig:apolar.Rd} shows that $\Rds$ reaches a sharp maximum beyond which it decreases with $Pe$.
This peak occurs at a smaller critical $Pe_c$ for higher particle loading, shifting the curves to the left: the maximum is at $Pe=9.6$, $6.8$ and $6.2$ for $\phipeff=0.09$, $0.271$ and $0.452$, respectively, where the droplet has swollen from its nominal $\Rd=24$ to $\Rds=26.3$, $28.9$ and $30.6$.
Visual inspection of the highly active regime, Fig.~\ref{fig:apolar.snaps}(c) for $Pe=7.5$ at the highest particle loading $\phipeff=0.452$, shows extreme droplet deformation, with poles forming at two opposite ends due to high active stresses.
For strongly anisotropic shapes, $Pe>Pe_c$, the droplet area decreases from the maximum reached near $Pe_c$, where the active stresses are distributed more isotropically and the AP coverage of the interface is relatively homogeneous [Fig.~\ref{fig:apolar.snaps}(b)].

Fig.~\ref{fig:apolar.alpha} shows the anisotropy factor $\alpha$ for the same dataset as Fig.~\ref{fig:apolar.Rd}, quantifying the deviation of the droplet from a circular shape.
A sharp transition is observed from $\alpha\ll1$ (isotropic droplet) to $\alpha\sim1$ (elongated) for the three considered concentrations, coinciding with the peak in Fig.~\ref{fig:apolar.Rd}. 
This indicates that for $Pe>Pe_c$ the activity is large enough to distort the isotropic droplet morphology.

\subsubsection{Enclosed active particle contribution to droplet diffusion}
\label{sec:active-results}

Having established the effect of a finite concentration of APs on the droplet shape, we focus on the unperturbed to weakly perturbed regime, $Pe<Pe_c$.
For these moderate activities we track the centroid of the droplet over time, calculate the time-averaged MSD of Eq.~\eqref{eq:msd}, average over $5$ independent realizations and fit the linear regime to obtain the diffusion coefficient $\Dd$.
In order to isolate the contribution of the active particles to transport, we suppress the bare droplet diffusion by removing the noise in the Model B dynamics, $\LLambda=0$ in Eq.~\eqref{eq:Cahn.dim}.

\begin{figure*}[htbp]
    \centering

    \subfloat[]{\includegraphics[width=0.32\linewidth]{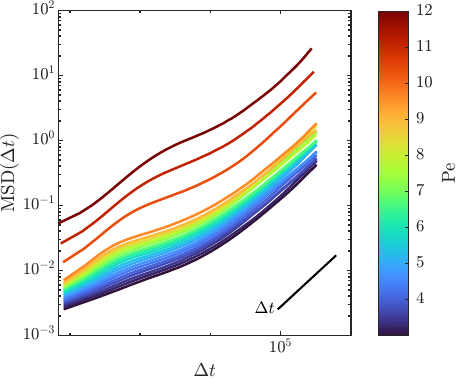}\label{fig:msd_Np18}}
    \hfill
    \subfloat[]{\includegraphics[width=0.32\linewidth]{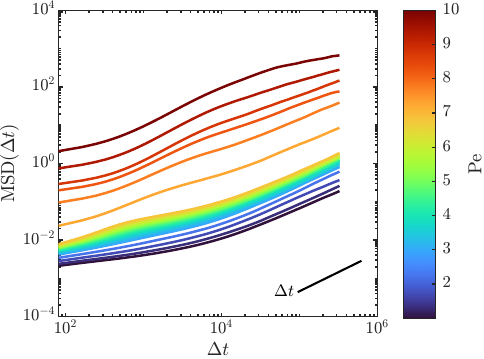}\label{fig:msd_Np54}}
    \hfill
    \subfloat[]{\includegraphics[width=0.32\linewidth]{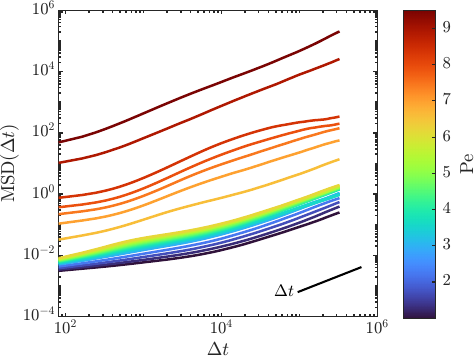}\label{fig:msd_Np90}}

    \caption{
        Mean squared displacement $\mathrm{MSD}(\Delta t)$ as a function of lag time $\Delta t$ for different values of $Pe$, for (a) $\phipeff=0.09$, (b) $\phipeff=0.271$ and (c) $\phipeff=0.452$. The solid line in the bottom right corner indicates the linear diffusive scaling $\sim \Delta t$.
    }
    \label{fig:apolar.msd}
\end{figure*}

Fig.~\ref{fig:apolar.msd} shows the time-averaged MSD as a function of lag time for a droplet of radius $\Rd=24$ in a box of size $L=256$ enclosing the three AP loadings:
$\phipeff=0.09$ in (a), $0.271$ in (b) and $0.452$ in (c).
In each panel the activity $Pe$ is indicated by the color bar on the right; the range of $Pe$ differs between loadings in order to better capture the diffusive regime.
As activity increases, the long-time diffusive regime shifts upwards, indicating that the diffusivity increases with activity.

To identify the contribution of activity to droplet transport, we derive an analytical description in the rigid-droplet limit, in which the droplet can translate but its shape is held fixed.
This approximation is appropriate in the weak-deformation regime, below the crossover activity identified in Fig.~\ref{fig:apolar.shape}.
The simulations discussed in this section are not restricted to this limit as they also resolve swelling, deformation, and eventual fragmentation of the droplet as activity is increased.

The full derivation is given in App.~\ref{app:active} while here we outline the main physical approximations:
starting from the Langevin equation for the particles, Eq.~\eqref{eq:brown.t.dim}, we sum over all particles to obtain the collective behavior of the AP suspension. 
On the one hand, forces arising from pair interactions cancel due to Newton's third law.
On the other hand, there is a finite contribution from the coupling with the phase field. 
The total force exerted onto the droplet is $\FF\equiv-\sum_i \ff_{i}^{cpl}$.
Assuming a rigid droplet we can, as for the case of the passive droplet, obtain a Langevin equation for the center of mass as $\Gd\dot{\XX} = \FF + \Theta$ where $\Theta$ is the thermal noise of the field. 

We write the particle positions relative to the droplet as $\rr_i=\XX+\uu_i$.
In the parameter range considered here, the particles remain confined throughout the simulations; we therefore neglect particle escape in the following force balance.
Integrating over an arbitrary but large time $T$ and substituting $\FF$ from the AP dynamic equations, we obtain the impulse balance equation
\begin{equation}
  \begin{split}
    \Geff\,\Delta X ={}& \gamma_tv_a\int_0^T\sum_i\cos\theta_i\,dt + \int_0^T\Theta\,dt
    \\
    &+ \sum_i\int_0^T\xi_{i,x}\,dt - \gamma_t\sum_i\Delta u_{i,x},
  \end{split}
  \label{eq:impulse.identity}
\end{equation}
with $\Delta X=X(T)-X(0)$ and $\Geff\equiv\Gd+\Np\gamma_t$.
The droplet and its contents thus move as a composite object with friction $\Geff$, driven by the self-propulsion forces $\gamma_tv_a\nnhat_i$ and by the thermal noises of field and particles. 
The last term is neglected at long times, since $|\uu_i|\leq\Rd$ bounds it, $|\Delta u_{i,x}|\leq2\Rd$.

Finally, we compute the variance of $\Delta X$ for $T\gg D_r^{-1}$.
The noise sources and the orientations are mutually independent, and each orientation diffuses freely, so that $\langle\cos\theta_i(t)\cos\theta_j(t')\rangle=\tfrac12\delta_{ij}\,e^{-D_r|t-t'|}$.
Each particle therefore acts on the droplet as a random force of amplitude $\gamma_tv_a$ and correlation time $D_r^{-1}$, and the $\Np$ contributions add incoherently, leading to
\begin{equation}
    \Dd = \frac{\kT}{\Geff} + \Np\left(\frac{\gamma_t}{\Geff}\right)^{\!2}\frac{v_a^2}{2D_r}.
    \label{eq:Dd.total}
\end{equation}
In the simulations, $\LLambda=0$, so that $\Theta=0$ and only the particle noise contributes to the thermal term, $\kT/\Geff\to\Np\gamma_t\kT/\Geff^2$.
Using $v_a=Pe\,\sigma D_r$ and $D_t=\sigma^2D_r/3$, we obtain
\begin{equation}
    \Dd = \Np \left(\frac{\gamma_t}{\Geff}\right)^{2} D_t \left( 1 + 3Pe^2/2 \right).
    \label{eq:Dd.active}
\end{equation}
The first term in brackets in Eq.~\eqref{eq:Dd.active} is the passive contribution from the particles' own Brownian motion,  while the second is the contribution from active stresses. \footnote{Neglecting the passive contribution of the APs, Eq.~\eqref{eq:Dd.active} maps onto the expression obtained by Kumar \textit{et al.}~\citep{kumar2026shape} for ABPs enclosed by a ring of $N_{beads}$ beads, upon taking $\Geff=\gamma_t(\Np+N_{beads})$.}

The ability of the APs to transfer their activity into the droplet diffusion is controlled by $\lambda\equiv\Np\gamma_t/\Geff$, the fraction of the total friction carried by the particles.
$\lambda$ depends on $Pe$ only through the swelling of the droplet, which increases $\Gd$ (Fig.~\ref{fig:apolar.Rd}).
For the parameters of Sec.~\ref{sec:model}, $\lambda\leq1.3\times10^{-2}$ in all simulations reported here (App.~\ref{app:exp.active}), so that $\Geff\simeq\Gd$ and the active contribution grows linearly with $\Np$.
Note also that $\Gd$ enters Eqs.~\eqref{eq:Dd.total} and \eqref{eq:Dd.active} only as an input, a point we return to in Sec.~\ref{sec:disc.experiments}.

In addition to the three AP concentrations, we consider two nominal droplet sizes, $\Rd=24$ and $\Rd=48$, and two system sizes, $L=128$ and $L=256$, in order to evaluate finite-size effects.
As shown in Fig.~\ref{fig:apolar.shape}, the activity at which droplet deformations become large decreases with particle loading.
Therefore, the upper bound of the activity range considered is lower for higher $\phipeff$.
The lower bound of the $Pe$ range is also lower for larger AP loading, because a well-converged diffusive regime is difficult to achieve at both low activity and small particle number.

\begin{figure}[htbp]
    \centering
    \includegraphics[width=\columnwidth]{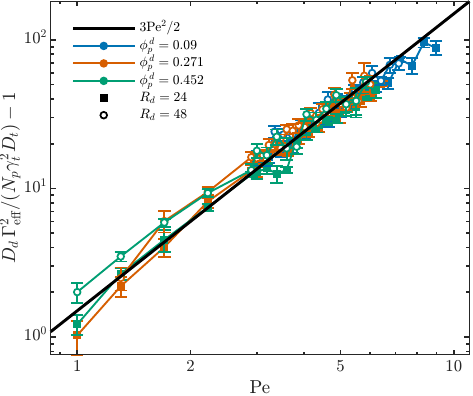}
    \caption{
        Droplet diffusion coefficient $\Dd$ in the presence of a surface fraction $\phipeff$ of APs with activity $Pe$.
        The diffusion coefficient is scaled according to the theoretical expression in Eq.~\eqref{eq:Dd.active}, with the theoretical prediction shown in black.
        Two nominal droplet sizes are used, $\Rd=24$ and $\Rd=48$, at fixed system size $L=256$.
    }
    \label{fig:apolar.D}
\end{figure}

Fig.~\ref{fig:apolar.D} shows the droplet diffusion coefficient scaled by $\Np D_t (\gamma_t/\Geff)^2$, in accordance with Eq.~\eqref{eq:Dd.active}, for two droplet sizes, $\Rd=24$ (filled squares) and $\Rd=48$ (open circles), and the three particle loadings.
The results agree quantitatively with the theoretical prediction $3Pe^2/2$ once the passive thermal baseline is subtracted.
We note that when calculating $\Gd$ (and thus $\Geff$) in Fig.~\ref{fig:apolar.D}, we use the \textit{measured} radius $\Rds$ rather than the \textit{nominal} radius $\Rd$, since droplets swell due to activity (Fig.~\ref{fig:apolar.Rd}).

Fig.~\ref{fig:apolar.D} collapses data from two droplet sizes at fixed system size $L=256$.
We observe no finite-size effects: for $\Rd=24$, the data for $L=128$ and $L=256$ coincide (App.~\ref{app:finite.size}).

\subsection{Aligning particles}
\label{sec:vicsek}

So far we have assumed that the particles are ABPs that interact with the surrounding medium, and have ignored particle-particle alignment.
In this section we explore the role of alignment.

\subsubsection{Velocity alignment}
\label{sec:vicsek-model}

We introduce particle-particle alignment through a Vicsek-like torque~\citep{vicsek_novel_1995,sese-sansa_velocity_2018} in Eq.~\eqref{eq:brown.r.dim},
\begin{equation}
    \frac{\mm_i}{\gamma_r} =
    J \sum_{r_{ij}<r_a} \sin \left( \theta_j -\theta_i \right),
    \label{eq:torque.vicsek}
\end{equation}
with $J$ the alignment rate and $r_a=4R$ the alignment radius~\citep{sese-sansa_velocity_2018}.
Comparing alignment with rotational diffusion, we obtain the dimensionless parameter
\begin{equation}
    g \equiv \frac{J}{D_r},
    \label{eq:g}
\end{equation}
which we use to tune the degree of polar interaction between APs.

\subsubsection{Polar order inside the droplet}
\label{sec:vicsek-flocking}

We consider a droplet of size $\Rd=24$ in a box of size $L=256$, enclosing a relatively concentrated suspension of APs at $\phipeff=0.452$.
We consider relatively low activities, $Pe=0.5$, $1$, $2$, and $4$, in order to reach larger values of the alignment $g$ while preserving the droplet morphology.

\begin{figure*}[htbp]
    \centering
    \subfloat[]{\includegraphics[width=0.48\linewidth]{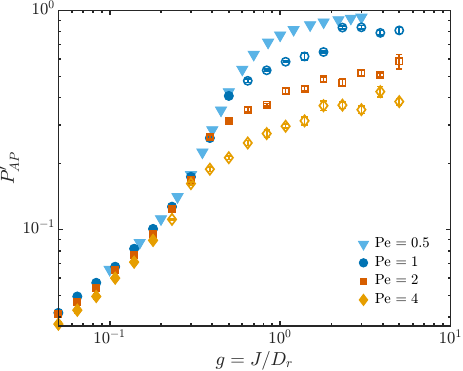}\label{fig:vicsek.polarisation}}
    \hfill
    \subfloat[]{\includegraphics[width=0.48\linewidth]{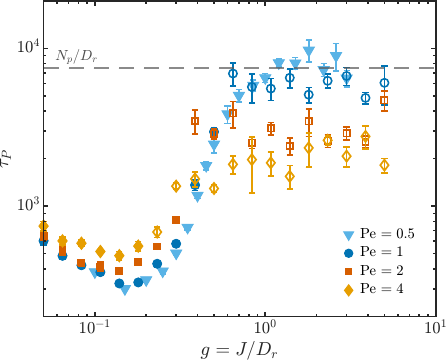}\label{fig:vicsek.polarisation.correlation}}
    \caption{Polarization and polarization autocorrelation time of the active particles.
    Filled symbols mark runs in which the droplet is still a single object, open symbols runs in which it has broken up.
    Error bars are the standard error over five blocks of each trajectory.
    In (b) the dashed line is $\Np/D_r$.
    }
    \label{fig:vicsek.flocking}
\end{figure*}

Fig.~\ref{fig:vicsek.polarisation} shows the coherent polarization $\Pap$, Eq.~\eqref{eq:Pprime}, as a function of $g$ for the four activities.
The coherent polarization rises sharply around $g_c\approx 0.34$, signalling the onset of polar ordering, in approximate agreement with previous bulk studies~\citep{sese-sansa_velocity_2018}.
Since the system contains a finite number of particles, we refer to this value as the onset of polar order rather than as evidence for a sharp critical point.
Below the onset, the four activities collapse onto a single curve, indicating that the ordering is controlled mainly by the competition between alignment and rotational diffusion.
Above it, the curves separate, with the more active suspensions reaching a lower degree of order at the same $g$.

Fig.~\ref{fig:vicsek.polarisation.correlation} shows that the AP orientations remain correlated over long times: $\tau_P$ grows from a few hundred below the onset to $\sim8\times10^3$ above it, compared with $D_r^{-1}=83$ for an isolated particle.
As shown in Fig.~\ref{fig:vicsek.collapse}, $\tau_P$ is also the persistence time of the droplet, and sets its crossover from ballistic to diffusive motion.
At low activity it saturates close to $\Np/D_r$, the persistence time of a flock that turns as a single body, whose orientation diffuses with $D_r/\Np$ (App.~\ref{app:abp.flock}).

\subsubsection{Morphology of a droplet enclosing polar particles}

\begin{figure}
    \centering
    \includegraphics[width=\columnwidth]{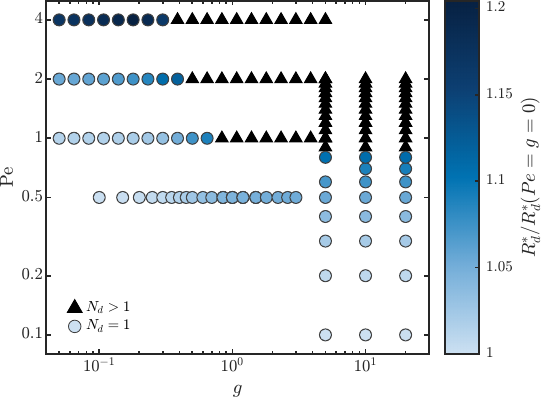}
    \caption{
       Fragmentation of a droplet enclosing polar APs with activity $Pe$ and alignment strength $g$.
       The droplet remains intact for the points marked as circles (number of droplets $N_d=1$) and is fragmented for those marked as triangles.
       The color indicates the measured radius $\Rds$, as shown in the color bar on the right, scaled by the measured passive droplet radius $\Rds(Pe=g=0)$.
    }
    \label{fig:vicsek.phasediagram}
\end{figure}

Fig.~\ref{fig:vicsek.phasediagram} shows the morphology of an otherwise isotropic droplet as a function of the activity $Pe$ and the alignment strength $g$ of the enclosed polar APs.
Circles indicate a preserved single-droplet morphology, while triangles indicate a fragmented droplet, i.e., a measured droplet count larger than one.
The color of the circles indicates the measured droplet radius, as the droplet swells due to both activity and polarization.
In the left-most part of the diagram we recover the swelling of the droplet in the apolar case, shown in Fig.~\ref{fig:apolar.Rd}.
As the alignment strength $g$ increases, the droplet first swells and then breaks at a value $g_b$ which is smaller for larger activity.
However, at small activity increasing $g$ does not lead to droplet breakup: alignment saturates the polarization, $\Pap(g\gg 1)\approx 1$, so that the APs already exert their stress on the droplet coherently and a further increase of $g$ does not increase it.

\subsubsection{Transport of a droplet enclosing polar particles}

\begin{figure*}[htbp]
    \centering
    \subfloat[]{\includegraphics[width=0.48\linewidth]{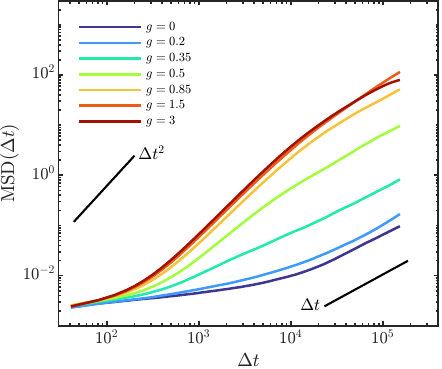}\label{fig:vicsek.msd_pe0p5}}
    \hfill
    \subfloat[]{\includegraphics[width=0.48\linewidth]{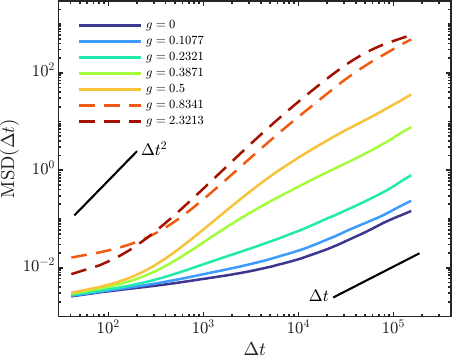}\label{fig:vicsek.msd_pe1}}
    \caption{
        MSD of the droplet enclosing Vicsek-like aligning particles with activity (a) $Pe=0.5$ and (b) $Pe=1$, for selected values of $g$.
        Solid lines indicate an intact droplet morphology, dashed lines a broken droplet.
    }
    \label{fig:vicsek.msd_combined}
\end{figure*}

Fig.~\ref{fig:vicsek.msd_combined} shows the MSD for $Pe=0.5$ in (a) and $Pe=1$ in (b) for selected values of $g$.
Solid lines correspond to an intact droplet morphology and dashed lines to broken droplets, according to Fig.~\ref{fig:vicsek.phasediagram}.
For sufficiently large $g$, the MSD displays a ballistic regime $\sim \Delta t^2$ at intermediate times, followed by a diffusive regime $\sim \Delta t$ at longer times.
This crossover is characteristic of an ABP~\citep{howse2007self}, but the MSD alone does not establish that the droplet follows ABP dynamics.
We relate the droplet drift, its velocity-persistence time, and its long-time diffusivity to the polarization dynamics of the enclosed particles to provide a quantitative way to identify the relevant correlation time and to assess how alignment modifies the droplet MSD.

\begin{figure}
    \centering
    \includegraphics[width=\columnwidth]{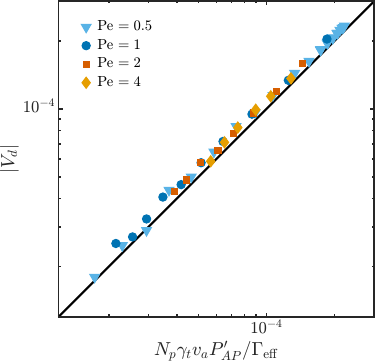}
    \caption{
       Droplet drift speed $|\VV_d|$ as a function of the AP polarization $\Pap$ multiplied by $\Np\gamma_t v_a/\Geff$, for the four activities.
       The line has unit slope and is the prediction of Eq.~\eqref{eq:V.coh}.
    }
    \label{fig:vicsek.velocity}
\end{figure}

Fig.~\ref{fig:vicsek.msd_pe0p5} shows that as $g$ increases, the ballistic part of the MSD shifts upwards, i.e., the droplet drift velocity increases.
In order to probe the effect of alignment on the ballistic regime, we measure the droplet drift velocity $\VV_d$ over time windows of duration $T_w=10449$, comparing the droplet displacement with the polarization accumulated by the APs over the same window.
If $\VV_d$ is due to the persistent motion of the enclosed APs, it should scale linearly with $v_a\PP$.
To relate $\VV_d$ to $\PP$ we use the rigid-droplet description of Eq.~\eqref{eq:impulse.identity}, with $\VV_d=\dot{\XX}$. Taking the mean of its vector form and recalling $\avg{\sum_i\nnhat_i}=\Np\PP$, we obtain
\begin{equation}
    \VV_d = \frac{\Np\gamma_t v_a}{\Geff}\,\PP,
    \label{eq:V.coh}
\end{equation}
which relates the polarization of the enclosed APs to the resulting drift velocity of the droplet.
Fig.~\ref{fig:vicsek.velocity} shows the droplet drift speed $|\VV_d|$ as a function of the particle polarization $\Pap$ multiplied by $\Np\gamma_t v_a/\Geff$, together with a line of unit slope.
This indicates that the APs transfer their propulsion to the containing droplet.

\begin{figure}
    \centering
    \includegraphics[width=\columnwidth]{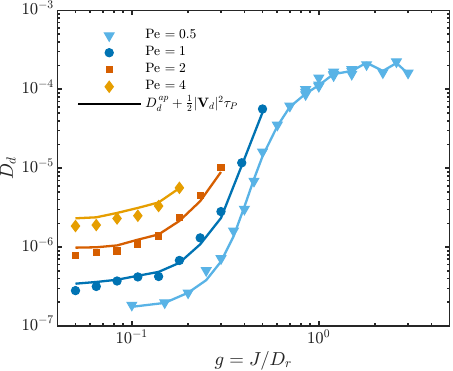}
    \caption{
        Droplet diffusivity as a function of the alignment strength $g$ for the single-droplet runs.
        Symbols are measured from the center-of-mass MSD and lines are Eq.~\eqref{eq:D.coh}, with nothing fitted.
    }
    \label{fig:vicsek.D}
\end{figure}

For long times, the MSD in Fig.~\ref{fig:vicsek.msd_combined} recovers a diffusive regime with an enhanced effective diffusion $\Dd$. 
For an ABP, the crossover time between the ballistic and the long-time diffusive regime is given by the persistence time. 
Assuming that the droplet moves as an ABP, $\Dd$ can be written as 
\begin{equation}
    \Dd = \Dap + \tfrac{1}{2}\,|\VV_d|^2\,\tau_P,
    \label{eq:D.coh}
\end{equation}
where $\Dap$ is the apolar diffusivity of Eq.~\eqref{eq:Dd.active}.
For $g=0$, the particles are incoherent and thus Eq.~\eqref{eq:D.coh} reduces to the apolar result, which is tested in Fig.~\ref{fig:apolar.D}. 
Fig.~\ref{fig:vicsek.D} compares the measured long-time $\Dd$ with Eq.~\eqref{eq:D.coh}.
Both $\Pap$ and $\tau_P$ are properties of the particles, and $\Geff$ follows from the measured droplet area.
Figure~\ref{fig:vicsek.D} shows that Eq.~\eqref{eq:D.coh} describes the measured $\Dd$ across the onset of polar ordering, where $\Dd$ grows by three orders of magnitude at $Pe=0.5$.
The comparison uses the measured polarization and its correlation time, rather than fitting the droplet MSD.

\begin{figure}
    \centering
    \includegraphics[width=\columnwidth]{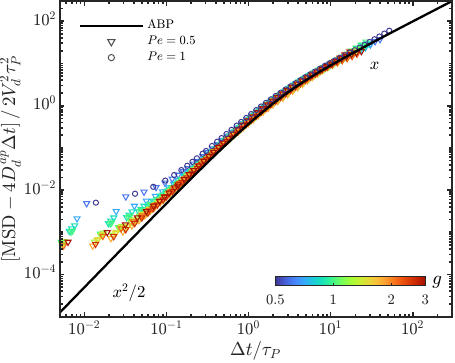}
    \caption{
        Droplet MSD with the apolar contribution subtracted and rescaled by the ABP parameters, Eq.~\eqref{eq:msd.abp}, as a function of $x\equiv\Delta t/\tau_P$, for the single-droplet runs with $|\VV_d|\tau_P>0.5$.
The color indicates $g$.
The solid line is the ABP result, $x-1+e^{-x}$, which tends to $x^2/2$ for $x\ll1$ and to $x$ for $x\gg1$.
    }
    \label{fig:vicsek.collapse}
\end{figure}

The persistence time of the droplet, and its role as the crossover time, can be tested directly on the full MSD.
For an ABP with drift velocity $\VV_d$, persistence time $\tau_P$ and translational diffusivity $\Dap$, the MSD is
\begin{equation}
  \begin{split}
    \mathrm{MSD}(\Delta t) - 4\Dap\,\Delta t ={}& 2|\VV_d|^2\tau_P^2
    \\
    &\times\left(\Delta t/\tau_P-1+e^{-\Delta t/\tau_P}\right).
  \end{split}
    \label{eq:msd.abp}
\end{equation}
Fig.~\ref{fig:vicsek.collapse} shows the MSD rescaled according to Eq.~\eqref{eq:msd.abp} for the simulations in which a significant ballistic regime is observed, $|\VV_d|\tau_P>0.5$.
For $\Delta t/\tau_P$ larger than approximately $0.3$, the MSD collapses onto the expected ABP-like behavior.
The lag time $\Delta t\sim\tau_P$ marks the crossover from the ballistic to the diffusive regime.
At shorter lag times the measured MSD lies above the ABP curve; App.~\ref{app:vicsek.memory} shows that this excess corresponds to an additional, faster-decaying contribution to the droplet velocity.

Figures~\ref{fig:vicsek.velocity}, \ref{fig:vicsek.D}, and \ref{fig:vicsek.collapse} show that the droplet motion can be described by an effective ABP model over the range of parameters where the comparison holds.
Its drift velocity is $\VV_d=\lambda v_a\PP$, while the persistence time $\tau_P$ is set by the correlation time of the collective particle polarization.
The droplet has no intrinsic propulsion: its mean drift vanishes for uncorrelated particle orientations and increases with their coherent polarization.
The collective persistence time can exceed the single-particle value $D_r^{-1}$ by a factor of order $\Np$ [Fig.~\ref{fig:vicsek.polarisation.correlation}].
Thus, the effective ABP dynamics emerge from the collective motion of the enclosed particles.

An MSD collapse by itself does not uniquely identify an ABP, since the MSD depends on the velocity autocorrelation and can therefore be reproduced by other stochastic processes with the same autocorrelation, such as run-and-tumble or active Ornstein--Uhlenbeck dynamics.
An ABP also has an approximately constant speed and a direction that undergoes rotational diffusion.
Appendix~\ref{app:abp.flock} tests these properties using the particle polarization, which sets the droplet speed $\lambda v_a|\PP|$ and its direction.
For $g\gtrsim1$, the polarization magnitude is narrowly distributed and its direction diffuses with coefficient $D_r/\Np$, as expected for a flock that turns approximately as a single body.
In this strong-alignment regime, the ABP description is therefore supported by both the MSD and the statistics of the polarization.
Closer to the onset of polar order, the speed fluctuations are larger and the direction decorrelates more rapidly.
The droplet nevertheless remains persistent, and the ABP expression provides a useful description of its MSD over the time range shown, but deviations from strict ABP dynamics are expected.

\section{Discussion}
\label{sec:discussion}

\subsection{Droplet friction: diffusive versus advective transport}
\label{sec:disc.friction}

A droplet described within Model B does not advect. Instead, it translates due to diffusive fluxes of the order parameter. 
As a consequence, its friction coefficient is proportional to its volume, $\Gd=4\psieq^2V_d/(MD)$ in $D$ dimensions [Eq.~\eqref{eq:app.exp.Gamma.D}], so that $\Dd\propto\Rd^{-D}$: $\Rd^{-2}$ in two dimensions, as in Eq.~\eqref{eq:Dd.passive} and Fig.~\ref{fig:bare.R}.
The same diffusive mechanism is present in the scaling found for kink diffusion in one dimension~\citep{kawakatsu_kink_1985} and for atomic clusters that move by bulk diffusion of their constituents~\citep{van_siclen_single_1995,khare_diffusion_1995}.
On the other hand, if momentum were conserved, the droplet would instead be advected by the solvent and follow the familiar Stokes friction, $\Gd=6\pi\eta\Rd$~\citep{bray_theory_2002}.

Beyond the scaling relation, the ratio between the Model B friction of the diffusive droplet and the Stokes friction, $\Gd/(6\pi\eta\Rd)$, grows as $(\Rd/\ell_{int})^2$ [Eq.~\eqref{eq:app.exp.ratio}], since the Model B droplet must transport its whole volume diffusively through an interface of molecular width.
For a $\mu$m-sized water--oil droplet this makes the Model B friction about seven orders of magnitude larger than the Stokes friction (App.~\ref{app:exp.passive}).
The Model B friction is therefore relevant only for droplets whose advection is arrested, such as domains in polymer blends or droplets embedded in a gel.

The rigid-droplet force balance used to derive the analytical transport expressions is a limiting description, not a restriction imposed on the full simulations.
In particular, our numerical analysis also follows the activity-induced swelling, shape changes, and breakup of the droplet.
The work of Kumar \textit{et al.}~\citep{kumar2026shape} considers ABPs enclosed by a flexible ring and provides a related result for the motion of a composite object in a rigid or weakly deforming regime.
Our analysis addresses a broader range of droplet morphologies and transport regimes, and additionally connects the apolar diffusivity and the polar, alignment-induced motion to analytical force-balance predictions.

In two dimensions, the Model B friction is proportional to the droplet area, $\Gd=2\psieq^2A_d/M$.
This is the same form as for a droplet sliding on a substrate with a friction $\zeta$ per unit area, for instance $\zeta=\eta/h$ across a lubrication film of thickness $h$.
At the level of the center of mass, the simulations are thus equivalent to a droplet with substrate friction $\zeta=2\psieq^2/M$; the two differ only in magnitude, which enters the theory through $\lambda$.
This is the situation we consider in Sec.~\ref{sec:disc.experiments}.

The additive contribution of the particle drags to the friction of the composite object also has a broader connection with coarse-grained descriptions of assemblies of active constituents.
For example, an active Rouse-type description has been used to relate the collective dynamics and center-of-mass motion of self-propelled colloidal strings to the dynamics of their constituent particles~\citep{chao_traveling_2025}.

\subsection{Predictions for experiments}
\label{sec:disc.experiments}

Eqs.~\eqref{eq:Dd.total}, \eqref{eq:V.coh}, and \eqref{eq:D.coh} depend on the droplet through its translational friction $\Gd$.
They can therefore be used as effective estimates for different experimental settings once the appropriate friction is specified (App.~\ref{app:experiments}).
This substitution assumes that the particle and droplet drags can be treated additively; hydrodynamic interactions, if important, would require a more complete treatment.
For apolar particles, the effect of activity is determined by the ratio of diffusivity of an active droplet and a reference passive one in which $\Dd(Pe=0)=\kT/\Geff$. 
Using Eq.~\eqref{eq:Dd.total} this ratio is 
\begin{equation}
    \frac{\Dd}{\kT/\Geff} = 1+\frac{3}{2}\lambda Pe^2,
    \label{eq:Dd.enh}
\end{equation}
which depends on the droplet only through the fraction $\lambda$. 
The ratio $\lambda$ can be written as 
\begin{equation}
    \lambda = \frac{\Np}{\Np+\Np^*},
\end{equation}
where $\Np^* = \Gd/\gamma_t$ is the ratio of the droplet friction and the AP one. 
It can also be understood as the number of APs needed for the AP friction contribution to be equal to the bare droplet one. 
For a droplet with Stokes friction $\Gd=6\pi \eta \Rd$, $\Np^*=\Rd/R$. 
Considering typical Janus colloids of radius $R\sim 0.5\,\mu$m and active velocity $10\,\mu$m\,s$^{-1}$ (leading to $Pe\simeq7.7$ with $D_r=1.3\,$s$^{-1}$) within a droplet of radius $\Rd\sim10\,\mu$m, $\Np^*\simeq20$, so that $\lambda=0.1$ is reached with only two colloids, for which Eq.~\eqref{eq:Dd.enh} gives an enhancement of about $10$; a loading of a few tens of colloids gives $\lambda>0.5$ and an enhancement above $40$.
On the other hand, a droplet sliding on a substrate across a lubrication film of thickness $h$ has $\Gd=\eta\pi\Rd^2/h$, so that $\Np^*=\Rd^2/(6Rh)$, larger than the Stokes value by the factor $\Rd/(6h)$.
For $h=100\,$nm, $\Np^*\simeq330$, and $40$ colloids, i.e., an area fraction $\phipeff=0.1$, give $\lambda\simeq0.1$ and an enhancement of about $10$.

For polar particles, the closest experimental realization is the quasi-two-dimensional droplet of Quincke rollers of Kokot \textit{et al.}~\citep{kokot_spontaneous_2022}, where the rollers propel by rolling on the bottom electrode.
When they form a single droplet-spanning vortex, $\PP=0$ by symmetry and the droplet remains nearly stationary; when the vortex splits into a counter-rotating doublet, $\PP$ becomes finite and the droplet moves persistently for the $2$--$3\,$s that the doublet survives.
This is qualitatively consistent with Eq.~\eqref{eq:V.coh}: the droplet velocity is set by the net polarization of the particles rather than by their activity.

\section{Conclusions}

We have studied the transport of droplets enclosing active Brownian particles using a hybrid phase-field model without explicit hydrodynamic flows.
The analysis combines a systematic characterization of the passive droplet, a description of the transport regimes generated by apolar particles, and an investigation of the persistent motion induced by particle alignment.

The passive analysis establishes the translational friction of a Model B droplet and its thermal diffusivity, $\Dd\propto\Rd^{-2}$ in two dimensions.
This result provides a reference to understand the friction of the composite droplet.
In the rigid-droplet limit, the total friction is $\Geff=\Gd+\Np\gamma_t$: the number of enclosed particles therefore affects the droplet mobility through the total drag, while their propulsion contributes an additional source of fluctuations.
The resulting analytical expressions provide a simple framework for estimating the transport of a composite object when its constituent and boundary frictions are known.

For apolar particles, we identify a range of activities in which the droplet remains weakly deformed and its diffusivity is quantitatively described by the rigid-droplet force balance.
The active contribution increases as $Pe^2$, with an amplitude controlled by the fraction $\lambda$ of the total friction carried by the particles.
The full simulations extend beyond this analytical regime and show how increasing activity produces swelling, strong deformation, and eventually fragmentation.
Thus, the rigid limit provides a useful analytical reference within a broader set of transport and morphology regimes.

When alignment is introduced, the collective polarization of the enclosed particles generates a persistent drift of the droplet.
The drift velocity is proportional to the particle polarization, while the long-time diffusivity and the ballistic-to-diffusive crossover are controlled by the polarization correlation time.
Comparing the measured MSD with the ABP expression allows to identify quantitatively this persistence time and to assess how alignment changes the droplet transport.
In the strong-alignment regime, the polarization magnitude is nearly constant and its direction diffuses as that of a flock, supporting an effective ABP description of the droplet.
Near the onset of polar order, larger fluctuations and faster decorrelation of the direction make a strict identification with ABP dynamics less conclusive: the droplet remains persistent, but deviations from the ideal ABP description can occur.

The comparison with different friction laws illustrates how the same force-balance expressions can be adapted to droplets in distinct environments, provided the relevant friction and the validity of additive drags are established.
Overall, our results show how the microscopic activity and alignment of confined particles are transmitted through a soft boundary and converted into enhanced diffusion or persistent transport of the enclosing droplet.
Including hydrodynamic flows in the present framework would allow these mechanical and hydrodynamic contributions to be studied on the same footing.

\begin{acknowledgments}
C.C. and I.P. acknowledge support from grant PID2024-156516NB-I00, funded by
MICIU/AEI/10.13039/501100011033 and by ERDF/EU, C.C. acknowledges grant
CNS2022-135395, funded by MICIU/AEI/10.13039/501100011033 and by the
European Union NextGenerationEU/PRTR. I.P. acknowledges support from Generalitat de Catalunya for financial support under Program Icrea Acad\`emia
\end{acknowledgments}

\clearpage
\appendix
\counterwithin{equation}{section}
\counterwithin{figure}{section}
\counterwithin{table}{section}
\section{Theory}
\label{app:theory}

\subsection{Bare droplet diffusion}
\label{app:passive}

We derive the translational friction coefficient of the droplet by projecting the Model B equation directly onto its translation mode, without assuming a sharp interface. Consider a circular droplet of radius $\Rd$ undergoing Model B
dynamics with mobility $M$ and temperature $\kT$. The free energy is a
functional of the order parameter $\psi(\rr,t)$, $F=F[\psi]$, with chemical
potential $\mu(\rr,t)=\delta F/\delta\psi$. The dynamics follow
\begin{equation}
  \partial_{t}\psi \;=\; M\nabla^{2}\mu \;+\; \nabla\cdot\LLambda ,
  \label{eq:app.modelB}
\end{equation}
where
\begin{equation}
  \begin{gathered}
  \avg{\Lambda_{i}} = 0 ,
  \\
  \avg{\Lambda_{i}(\rr,t)\,\Lambda_{j}(\rr',t')}
  = 2\kT M\,\delta_{ij}\,\delta(\rr-\rr')\,\delta(t-t').
  \end{gathered}
  \label{eq:app.noise}
\end{equation}
We work throughout in the physics Fourier convention,
\begin{equation}
  \begin{gathered}
  \Ft{f}(\qq) = \int d^{D}r\; f(\rr)\,\ee^{-\ii\qq\cdot\rr} ,
  \\
  f(\rr) = \frac{1}{(2\pi)^{D}}\int d^{D}q\;\Ft{f}(\qq)\,\ee^{\ii\qq\cdot\rr} ,
  \end{gathered}
\end{equation}
with $D$ the spatial dimension, so that
\begin{equation}
  \begin{gathered}
  \Ft{\partial_{i}f} = \ii q_{i}\,\Ft{f} ,
  \qquad
  \Ft{\nabla^{2}f} = -q^{2}\,\Ft{f} ,
  \\
  \Ft{\nabla^{-2}f} = -\frac{\Ft{f}}{q^{2}} .
  \end{gathered}
  \label{eq:app.conventions}
\end{equation}

We assume that the droplet has the form
\begin{equation}
  \psi(\rr,t) \;=\; \varphi\!\left(\rr-\XX(t)\right),
  \label{eq:app.ansatz}
\end{equation}
where $\varphi$ is the spatial profile of the rigid droplet, which translates with its center of mass $\XX(t)$. Then
\begin{equation}
  \partial_{t}\psi \;=\; -\dot{\XX}\cdot\nabla\varphi
  \;=\; -\dot{X}_{j}\,\partial_{j}\varphi ,
  \qquad
  \frac{\partial\psi}{\partial X_{i}} \;=\; -\partial_{i}\varphi .
  \label{eq:app.kinematics}
\end{equation}

To obtain an overdamped equation of motion for $\XX(t)$, we apply the operator
$\nabla^{-2}$ to Eq.~\eqref{eq:app.modelB} and multiply by $\tfrac{1}{M}\partial_{i}\varphi$,
\begin{equation}
  \begin{split}
  -\frac{1}{M}\,\dot{X}_{j}\,\left(\partial_{i}\varphi\right)
     \nabla^{-2}\!\left(\partial_{j}\varphi\right)
  ={}&
  \left(\partial_{i}\varphi\right)\nabla^{-2}\!\left(\nabla^{2}\mu\right)
  \\
  &+
  \frac{1}{M}\left(\partial_{i}\varphi\right)
     \nabla^{-2}\!\left(\nabla\cdot\LLambda\right).
  \end{split}
\end{equation}
Using $\nabla^{-2}\nabla^{2}\mu=\mu$ and integrating over space,
\begin{equation}
  \begin{split}
  &-\frac{1}{M}\,\dot{X}_{j}\!\int\!d^{D}r\;
     \left(\partial_{i}\varphi\right)
     \nabla^{-2}\!\left(\partial_{j}\varphi\right)
  \\
  &\quad=
  \int\!d^{D}r\;\left(\partial_{i}\varphi\right)\mu
  +
  \frac{1}{M}\!\int\!d^{D}r\;\left(\partial_{i}\varphi\right)
     \nabla^{-2}\!\left(\nabla\cdot\LLambda\right).
  \end{split}
  \label{eq:app.projected}
\end{equation}

The first term on the right-hand side is the generalized driving force acting on $\XX$,
\begin{equation}
  \int\!d^{D}r\;\left(\partial_{i}\varphi\right)\mu
  \;=\;
  -\int\!d^{D}r\;\frac{\delta F}{\delta\psi}
     \left[\frac{\partial\psi}{\partial X_{i}}\right]
  \;=\;
  -\frac{\partial F}{\partial X_{i}}.
\end{equation}
The drag term is
\begin{equation}
  \begin{split}
  &-\frac{1}{M}\,\dot{X}_{j}\!\int\!d^{D}r\;
     \left(\partial_{i}\varphi\right)
     \nabla^{-2}\!\left(\partial_{j}\varphi\right)
  \\
  &\quad=
  \dot{X}_{j}
    \left[-\frac{1}{M}\int\!d^{D}r\;
      \left(\partial_{i}\varphi\right)
      \nabla^{-2}\!\left(\partial_{j}\varphi\right)\right]
  = \Gamma_{ij} \dot{X}_{j},
  \end{split}
\end{equation}
where $\Gamma_{ij}$ can be evaluated using Parseval's theorem,
\begin{equation}
    \Gamma_{ij} = \frac{1}{M}\,\frac{1}{(2\pi)^{D}}\int\!d^{D}q\;
     \frac{q_{i}q_{j}}{q^{2}}\;\left|\varphi_{\qq}\right|^{2}.
     \label{eq:app.Gamma.fourier}
\end{equation}
The drag friction $\Gamma_{ij}$ is in general a tensor, for a droplet with an arbitrary shape.  
Since $\varphi_{\qq}$ is radial, we obtain
\begin{equation}
  \begin{split}
    \Gamma_{ij}&=\delta_{ij}\,\frac{1}{M\,D}\,\frac{1}{(2\pi)^{D}}
        \int\!d^{D}q\;\left|\varphi_{\qq}\right|^{2}
    \\
    &= \delta_{ij}\,\frac{1}{M\,D}\int\!d^{D}r\;
        \left[\psi-\psi_{\infty}\right]^{2} ,
  \end{split}
  \label{eq:app.Gamma.iso}
\end{equation}
where we have subtracted $\psi_{\infty}$ to prevent the integral from diverging.\footnote{$\Gamma_{ij}$ depends on $\varphi$ only through $\partial_i\varphi$, so a constant shift of $\varphi$ leaves it unchanged.}

The noise term is
\begin{equation}
  \frac{1}{M}\int\!d^{D}r\;\left(\partial_{i}\varphi\right)
    \nabla^{-2}\!\left(\nabla\cdot\LLambda\right)
  \;=\; \,\xi_{i} .
\end{equation}
Again by Parseval's theorem, with
\begin{align}
  \Ft{\partial_{i}\varphi} &= \ii q_{i}\,\varphi_{\qq} ,\\
  \Ft{\nabla^{-2}\nabla\cdot\LLambda}
    &= -\frac{1}{q^{2}}\,\Ft{\nabla\cdot\LLambda} ,\\
  \Ft{\nabla\cdot\LLambda} &= \ii\,\qq\cdot\LLambda_{\qq}
    \;=\; \ii\,q_{k}\Lambda_{\qq k} ,
\end{align}
we get
\begin{equation}
  \begin{split}
  \xi_{i}
  &= \frac{1}{M}\,\frac{1}{(2\pi)^{D}}\int\!d^{D}q\;
     \left(\ii q_{i}\varphi_{\qq}\right)
     \left(-\frac{\ii q_{k}\Lambda_{\qq k}}{q^{2}}\right)^{\!*}
  \\
  &= -\frac{1}{M}\,\frac{1}{(2\pi)^{D}}\int\!d^{D}q\;
     \frac{q_{i}q_{k}}{q^{2}}\;
     \varphi_{\qq}\,\Lambda_{\qq k}^{*} .
  \end{split}
  \label{eq:app.xi}
\end{equation}

We now evaluate the correlator. In Fourier space Eq.~\eqref{eq:app.noise} reads
$\avg{\Lambda_{\qq k}^{*}\,\Lambda_{\qq' l}}
 = 2\kT M\,\delta_{kl}\,(2\pi)^{D}\delta(\qq-\qq')\,\delta(t-t')$, so
\begin{align}
  \avg{\xi_{i}(t)\,\xi_{j}(t')}
  &= \frac{1}{M^{2}}\,\frac{1}{(2\pi)^{2D}}
     \int\!d^{D}q\;\frac{q_{i}q_{k}}{q^{2}}\,\varphi_{\qq}
     \nonumber\\
  &\quad\times
     \int\!d^{D}q'\;\frac{q'_{j}q'_{l}}{q'^{2}}\,\varphi_{\qq'}^{*}\,
     \avg{\Lambda_{\qq k}^{*}\Lambda_{\qq' l}}
     \nonumber\\[2pt]
  &= \frac{2\kT M}{M^{2}}\,\frac{1}{(2\pi)^{D}}
     \int\!d^{D}q\;\frac{q_{i}q_{k}\,q_{j}q_{k}}{q^{4}}\,
     \left|\varphi_{\qq}\right|^{2}
     \nonumber\\
  &\quad\times\delta(t-t')
     \nonumber\\[2pt]
  &= \frac{2\kT}{M}\,\frac{1}{(2\pi)^{D}}
     \int\!d^{D}q\;\frac{q_{i}q_{j}}{q^{2}}\,
     \left|\varphi_{\qq}\right|^{2}\,\delta(t-t')
     \nonumber\\[2pt]
  &= 2\kT\,\Gamma_{ij}\,\delta(t-t') ,
  \label{eq:app.correlator}
\end{align}
using $q_{k}q_{k}=q^{2}$ in the third line, which reproduces exactly the
integral in Eq.~\eqref{eq:app.Gamma.fourier} defining $\Gamma_{ij}$. 
Note that one of the two factors of $M$ is canceled by the $M$ carried by the noise strength in Eq.~\eqref{eq:app.noise}; this is why $\Gamma_{ij}$ appears here with no leftover factor.
The projected noise thus satisfies the fluctuation–dissipation relation with friction $\Gamma_{ij}$.

Collecting terms,
\begin{equation}
  \Gamma_{ij}\,\dot{X}_{j}  
  \;=\; \Gd\,\dot{X}_{i}
  \;=\; -\frac{\partial F}{\partial X_{i}} \;+\; \xi_{i} ,
\end{equation}
where
\begin{equation}
  \begin{gathered}
  \Gd = \frac{1}{M\,D}\int\!d^{D}r\;
    \left[\psi(r)-\psi_{\infty}\right]^{2} ,
  \\
  \avg{\xi_{i}\,\xi_{j}} = 2\kT\,\Gd\,\delta_{ij}\,\delta(t-t') .
  \end{gathered}
  \label{eq:app.final}
\end{equation}

For $D=2$ and a sharp interface,
\begin{equation}
  \left[\psi(r)-\psi_{\infty}\right]
  \;=\;
  \begin{cases}
    2\psieq , & r<\Rd \\[2pt]
    0 , & r>\Rd
  \end{cases}
\end{equation}
so that
\begin{equation}
  \Gd
  \;=\; \frac{1}{M\,D}\,(2\pi)\int_{0}^{\Rd}\!d r\; r\,
        \left(2\psieq\right)^{2}
  \;=\; \frac{2\pi\,\psieq^{2}\,\Rd^{2}}{M} ,
  \label{eq:app.Gamma.2d}
\end{equation}
which corresponds to an evaporation-condensation mechanism, distinct from Stokes drag, with no momentum conservation or hydrodynamics involved. By the Einstein relation,
\begin{equation}
  \Dd \;=\; \frac{\kT}{\Gd}
  \;=\; \frac{\kT\,M}{2\pi\,\psieq^{2}\,\Rd^{2}} ,
  \label{eq:app.D.2d}
\end{equation}
which is Eq.~\eqref{eq:Dd.passive} of the main text. It matches the numerically observed $\Rd^{-2}$ scaling (Fig.~\ref{fig:bare.R}) and the expected linear dependence on $\kT$ (Fig.~\ref{fig:bare.temp}) once fluctuation-dissipation is restored, i.e., with the stochastic flux $\LLambda$ of Eq.~\eqref{eq:Cahn.dim} switched on.

Written in terms of the droplet area rather than its radius, Eq.~\eqref{eq:app.Gamma.2d} reads $\Gd=2\psieq^2 A_d/M$, with $A_d=\pi\Rd^2$. This is the form used when comparing with simulations, where the droplet swells with activity and the measured area $\Ads$ must be used in place of the nominal one; see Sec.~\ref{sec:active-results}.

\subsection{Droplet enclosing ABPs}
\label{app:active}

Consider $\Np$ ABPs (self-propulsion speed $v_a$, translational friction $\gamma_t$, rotational diffusivity $D_r$, orientation $\nnhat_i=(\cos\theta_i,\sin\theta_i)$) confined inside the droplet, in the regime where the droplet remains circular, $Pe<Pe_c$ (Sec.~\ref{sec:morphology-results}).
We assume the droplet to be undeformable by the ABPs, which are completely confined within the droplet at all times.

The $x$-component of the overdamped Langevin equation of particle $i$, Eq.~\eqref{eq:brown.t.dim}, is
\begin{equation}
    \gamma_t\dot x_i(t) = \gamma_tv_a\cos\theta_i(t) + f_{i,x}^{cpl}(t) + f_{i,x}^{pp}(t) + \xi_{i,x}(t),
    \label{eq:s1}
\end{equation}
with $\langle\xi_{ia}(t)\xi_{jb}(t')\rangle=2\gamma_t\kT\,\delta_{ij}\delta_{ab}\delta(t-t')$, $f_{i,x}^{cpl}$ the force exerted by the field on particle $i$, and $f_{i,x}^{pp}=-\partial_{x_i}\sum_{j\neq i}U(r_{ij})$ the pair force.

We integrate over a time $T$ larger than any of the diffusive time scales present in the system: $\sigma^2/D_t$, $D_r^{-1}$, $\Rd^2/\Dd$.
The $x$-component of the displacement of particle $i$ over this time is
\begin{equation}
    \Delta x_i\equiv x_i(T)-x_i(0).
\end{equation}
Summing Eq.~\eqref{eq:s1} over all particles leads to
\begin{equation}
  \begin{split}
    \gamma_t\sum_i\Delta x_i ={}& \gamma_tv_a\int_0^T\sum_i\cos\theta_i\,dt + \int_0^T\sum_if_{i,x}^{cpl}\,dt
    \\
    &+ \int_0^T\sum_if_{i,x}^{pp}\,dt + \sum_i\int_0^T\xi_{i,x}\,dt,
  \end{split}
  \label{eq:s3}
\end{equation}
where the interparticle forces sum to zero, since they are internal and depend only on relative positions. 

With $\psi=\varphi(\rr-\XX)$, $F_{BM}$ does not depend on $\XX$ and $F_{pp}$ does not depend on $\psi$, while $F_{cpl}$ depends on $\XX$ only through $\rr_i-\XX$; the force on the droplet is therefore $F_X\equiv-\partial F/\partial X=-\sum_if_{i,x}^{cpl}$.
Substituting into Eq.~\eqref{eq:s3},
\begin{equation}
  \begin{split}
    \gamma_t\sum_i\Delta x_i ={}& \gamma_tv_a\int_0^T\sum_i\cos\theta_i\,dt
    \\
    &- \int_0^TF_X\,dt + \sum_i\int_0^T\xi_{i,x}\,dt.
  \end{split}
  \label{eq:s5}
\end{equation}

We decompose the position of each particle as $\rr_i=\XX+\uu_i$, where $\XX$ is the position of the center of mass of the droplet and $\uu_i$ is the position of the particle relative to it.
Substituting, we obtain
\begin{equation}
  \begin{split}
    \gamma_t\Np\,\Delta X ={}& \gamma_tv_a\int_0^T\sum_i\cos\theta_i\,dt - \int_0^TF_X\,dt
    \\
    &+ \sum_i\int_0^T\xi_{i,x}\,dt - \gamma_t\sum_i\Delta u_{i,x},
  \end{split}
  \label{eq:s7}
\end{equation}
where $\Delta X = X(T)-X(0)$.

With a droplet friction coefficient $\Gd$, given for the Model B droplet by Eq.~\eqref{eq:app.Gamma.2d}, we write the droplet equation of motion as
\begin{equation}
    \Gd\dot X = F_X + \Theta(t), \qquad \langle\Theta(t)\Theta(t')\rangle = 2\kT\Gd\,\delta(t-t'),
    \label{eq:s8a}
\end{equation}
with $\Theta$ the noise of the conserved field.
Integrating over $[0,T]$, substituting into Eq.~\eqref{eq:s7} and collecting $\Delta X$,
\begin{equation}
  \begin{split}
    (\Gd+\Np\gamma_t)\,\Delta X ={}& \gamma_tv_a\int_0^T\sum_i\cos\theta_i\,dt + \int_0^T\Theta\,dt
    \\
    &+ \sum_i\int_0^T\xi_{i,x}\,dt - \gamma_t\sum_i\Delta u_{i,x},
  \end{split}
  \label{eq:app.impulse}
\end{equation}
which is Eq.~\eqref{eq:impulse.identity} of the main text,
where we define the effective friction coefficient
\begin{equation}
    \Geff \equiv
    \Gd+\Np\gamma_t,
\end{equation}
which includes the contribution of the enclosed particles.

We now take the variance of $\Delta X$.
The noises $\Theta$ and $\xi_{i,x}$ and the orientations $\theta_i$ are mutually independent, so the cross terms vanish.
The term $\gamma_t\sum_i\Delta u_{i,x}$ is bounded, $|\Delta u_{i,x}|\leq2\Rd$, so its contribution to $\mathrm{Var}(\Delta X)/T$ vanishes for large $T$.
The white noises give $\mathrm{Var}\big(\int_0^T dt\,\Theta\big)=2\kT\Gd T$ and $\mathrm{Var}\big(\sum_i\int_0^T dt\,\xi_{i,x}\big)=2\Np\gamma_t\kT T$.
The orientation of each particle diffuses freely, $\langle\cos\theta_i(t)\cos\theta_j(t')\rangle=\tfrac12\delta_{ij}e^{-D_r|t-t'|}$, as in the main text, so that for $T\gg D_r^{-1}$
\begin{equation}
  \begin{split}
    \mathrm{Var}\Big(\int_0^T dt\sum_i\cos\theta_i\Big)
    &=\frac{\Np}{2}\int_0^T dt\int_0^T dt'\, e^{-D_r|t-t'|}
    \\
    &\simeq\frac{\Np T}{D_r}.
  \end{split}
\end{equation}
Adding the three contributions and using $\Dd=\mathrm{Var}(\Delta X)/2T$ gives the droplet diffusion coefficient
\begin{equation}
    \Dd = \frac{\kT}{\Geff} + \Np\left(\frac{\gamma_t}{\Geff}\right)^{\!2}\frac{v_a^2}{2D_r}.
    \label{eq:D_tot.exact}
\end{equation}

In the simulations of active droplets we suppress the passive thermal fluctuations in $\psi$ by setting $\LLambda=0$.
For this reason, we remove the $\Theta$ contribution and write
\begin{equation}
    \Dd = \Np\left(\frac{\gamma_t}{\Geff}\right)^{\!2}\left(\frac{v_a^2}{2D_r} + D_t \right),
\end{equation}
where $D_t=\kT/\gamma_t$ is the passive translational diffusion coefficient of the ABPs. In terms of the P\'eclet number,
\begin{equation}
    \Dd = \Np D_t \left(\frac{\gamma_t}{\Geff}\right)^{\!2}\left(
    1+\frac{3}{2}Pe^2
    \right),
\end{equation}
where we have used $D_t=\sigma^2 D_r/3$.
\section{Comparison with experiments}
\label{app:experiments}

Simulations and experiments are compared through dimensionless groups: $\lambda$ and $Pe$ for the contribution of the particles, and $\Rd/\ell_{int}$ for the friction of a Model B droplet.
This appendix collects the expressions and estimates used in Sec.~\ref{sec:discussion}.

\subsection{Friction of the passive droplet}
\label{app:exp.passive}

The order parameter is a composition difference, $\psi=\phi_A-\phi_B$ with $\phi_A+\phi_B=1$, so that $\psieq\leq1$; for immiscible liquids such as water and oil we take $\psieq=1$.
The coefficients of Eq.~\eqref{eq:F.BM} are related to the surface tension $\gamma_{AB}=2\sqrt{2\kappa\tau^3}/(3u)$, the interfacial width $\ell_{int}=\sqrt{\kappa/\tau}$ and $\psieq^2=\tau/u$ by
\begin{equation}
    \tau\,\psieq^{2} = \frac{3\,\gamma_{AB}}{2\sqrt{2}\,\ell_{int}} ,
    \qquad
    \kappa=\tau\,\ell_{int}^{2} .
    \label{eq:app.exp.tau}
\end{equation}
Linearizing Eq.~\eqref{eq:Cahn.dim} about either coexisting phase, where the bulk free-energy density of Eq.~\eqref{eq:F.BM}, $-\tau\psi^2/2+u\psi^4/4$, has second derivative $2\tau$ at $\psi=\pm\psieq$, gives $\partial_t\delta\psi=2M\tau\nabla^2\delta\psi$ at small wavevector, so that the interdiffusion coefficient within a coexisting phase is
\begin{equation}
    D_m = 2\,M\,\tau .
    \label{eq:app.exp.M}
\end{equation}

For a droplet of volume $V_d$ with a sharp interface, $\ell_{int}\ll\Rd$, Eq.~\eqref{eq:app.final} gives in $D$ dimensions
\begin{equation}
    \Gd = \frac{4\,\psieq^{2}\,V_d}{M\,D} ,
    \label{eq:app.exp.Gamma.D}
\end{equation}
which reduces to Eq.~\eqref{eq:app.Gamma.2d} for $D=2$.
For $D=3$, Eqs.~\eqref{eq:app.exp.tau} and \eqref{eq:app.exp.M} give
\begin{equation}
    \Gd = \frac{8\sqrt{2}\,\pi}{3}\;\frac{\gamma_{AB}\,\Rd^{3}}{\ell_{int}\,D_m} ,
    \label{eq:app.exp.Gamma.3d}
\end{equation}
and the ratio to the Stokes friction of a droplet in a solvent of viscosity $\eta$ is
\begin{equation}
    \frac{\Gd}{6\pi\eta\Rd}
    = \frac{4\sqrt{2}}{9}\;\mathcal{N}\left(\frac{\Rd}{\ell_{int}}\right)^{2} ,
    \qquad
    \mathcal{N}\equiv\frac{\gamma_{AB}\,\ell_{int}}{\eta\,D_m} .
    \label{eq:app.exp.ratio}
\end{equation}
For molecular liquids $\mathcal{N}$ lies between about $1$ (surfactant-laden interface) and $50$ (bare water--alkane interface), so the ratio is set by $(\Rd/\ell_{int})^2$.
A surfactant-stabilized water--oil interface, with $\gamma_{AB}=1\,$mN\,m$^{-1}$, $\ell_{int}=1\,$nm, $D_m=10^{-9}\,$m$^2$s$^{-1}$ and $\eta=1\,$mPa\,s, has $\mathcal{N}=1$, and a droplet of radius $\Rd=10\,\mu$m has $\Gd=11.8\,$kg\,s$^{-1}$, a factor $6\times10^{7}$ larger than its Stokes friction.
Transport through the interface is therefore negligible against advection for a droplet in a liquid, and in Sec.~\ref{sec:disc.experiments} $\Gd$ is taken as the friction of the droplet against its environment.

\subsection{Friction carried by the particles}
\label{app:exp.active}

In terms of $\lambda=\Np\gamma_t/\Geff$, the ratio of the two terms of Eq.~\eqref{eq:D_tot.exact} in $D$ dimensions is
\begin{equation}
    \frac{D_{active}}{D_{thermal}}
    = \lambda\;\frac{v_a^{2}}{D(D-1)\,D_r\,D_t} ,
    \label{eq:app.exp.ratio.act}
\end{equation}
since $v_a^2/(2D_r)$ in Eq.~\eqref{eq:D_tot.exact} becomes $v_a^2/[D(D-1)D_r]$.
The enhancement of Eq.~\eqref{eq:Dd.enh} is $\Dd/\Dd(Pe=0)=1+D_{active}/D_{thermal}$; with $D_t=\sigma^2D_r/3$ it equals $1+\tfrac32\lambda Pe^2$ in two dimensions and $1+\tfrac12\lambda Pe^2$ in three.

The number $\Np^*=\Gd/\gamma_t$ of Sec.~\ref{sec:disc.experiments} can be written as $\Np^*=\phi_p^*V_d/v_p$, with $v_p$ the particle volume and
\begin{equation}
    \phi_p^{*}=\frac{\Gd/V_d}{\gamma_t/v_p} ,
    \label{eq:app.exp.phistar}
\end{equation}
so that $\lambda=\phipeff/(\phipeff+\phi_p^*)$.
For the Model B friction, $\phi_p^{*}=4\psieq^{2}v_p/(D\gamma_tM)$ does not depend on $\Rd$.
For the parameters of Sec.~\ref{sec:model}, $\Gd/A_d=4.20$ and $\gamma_t/(\pi R^2)=0.119$, so that $\phi_p^{*}=35.4$, $\Np^*\simeq7\times10^{3}$ for $\Rd=24$, and $\lambda\leq1.3\times10^{-2}$ in all simulations reported here.
For particles with Stokes friction $\gamma_t=6\pi\eta R$, a droplet with Stokes friction has $\Np^*=\Rd/R$, and a droplet sliding on a lubrication film of thickness $h$ and viscosity $\eta$, $\Gd=\eta\pi\Rd^2/h$, has $\Np^*=\Rd^2/(6Rh)$.

\subsection{Polar particles}
\label{app:exp.polar}

In terms of $\lambda$, Eq.~\eqref{eq:V.coh} reads $\VV_d=\lambda\,v_a\,\PP$, so that $\VV_d\to v_a\PP$ for $\lambda\to1$, independently of $\Np$, $\Rd$ and the interfacial properties.
The persistence length of the droplet is $\ell_p^{d}=|\VV_d|\tau_P$.
In the simulations, $\tau_P\lesssim\Np/D_r$ and $\Pap\leq1$ give $\ell_p^{d}\lesssim\lambda\,Pe\,\sigma\,\Np\simeq3.9\,Pe$ for $\phipeff=0.452$, which is below $\Rd=24$ for all single droplets ($Pe\leq4$), consistent with the short ballistic regime in Fig.~\ref{fig:vicsek.msd_combined}.

\section{Finite-size effects}
\label{app:finite.size}

\begin{figure}
    \centering
    \includegraphics[width=\columnwidth]{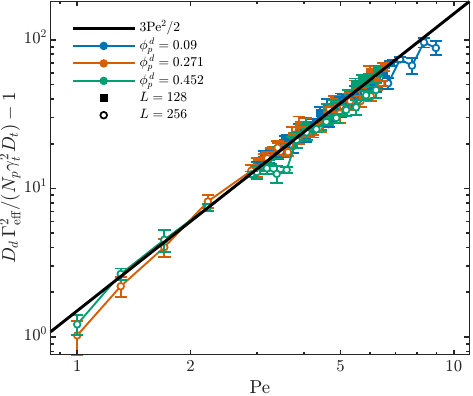}
    \caption{
    Finite-size check for the droplet diffusion coefficient $\Dd$ in the presence of a surface fraction $\phipeff$ of APs with activity $Pe$.
        The diffusion coefficient is scaled according to the theoretical expression in Eq.~\eqref{eq:Dd.active}, with the theoretical prediction shown in black.
        Two system sizes are considered, $L=128$ and $L=256$, for a fixed droplet size $\Rd=24$.
        }
    \label{fig:apolar.D.box}
\end{figure}

In Fig.~\ref{fig:apolar.D} the largest droplet, $\Rd=48$, has a diameter $2\Rd=96$, which is not negligible compared with the lateral system size $L=256$.
In order to assess finite-size effects through the periodic boundary, we compare the same droplet size, $\Rd=24$, in two box sizes, $L=128$ and $256$; for $L=128$ the ratio $2\Rd/L$ is the same as for $\Rd=48$ at $L=256$.
Fig.~\ref{fig:apolar.D.box} shows that the data for $L=128$ and $L=256$ collapse without discrepancy, so that the periodic boundary conditions do not play a significant role and the results of Fig.~\ref{fig:apolar.D} for $\Rd=48$ are not affected by system size.

\clearpage
\section{MSD at higher activity}

In Fig.~\ref{fig:vicsek.msd_combined} of the main text we show the MSD for polar particles only at the two lowest activities, which are representative of the two characteristic regimes:
ballistic at intermediate lag times and diffusive at longer times.

\begin{figure}
    \centering
    \includegraphics[width=\columnwidth]{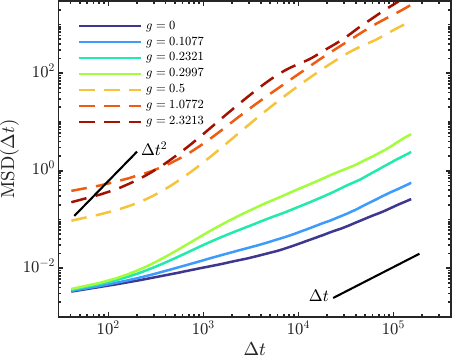}
    \caption{MSD of the droplet enclosing Vicsek-like aligning particles with activity $Pe=2$, for selected values of $g$. Solid lines indicate an intact droplet morphology, dashed lines a broken droplet.}
    \label{fig:app.vicsek.msd.pe2}
\end{figure}

\begin{figure}
    \centering
    \includegraphics[width=\columnwidth]{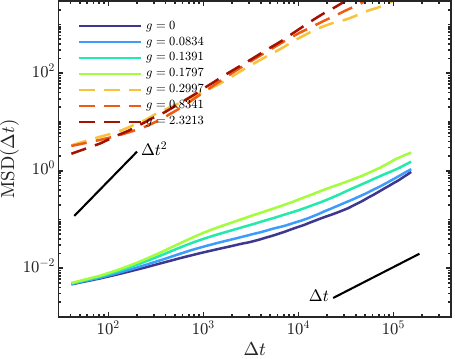}
    \caption{MSD of the droplet enclosing Vicsek-like aligning particles with activity $Pe=4$, for selected values of $g$. Solid lines indicate an intact droplet morphology, dashed lines a broken droplet.}
    \label{fig:app.vicsek.msd.pe4}
\end{figure}

For completeness, Figs.~\ref{fig:app.vicsek.msd.pe2} and \ref{fig:app.vicsek.msd.pe4} show the same MSD for $Pe=2$ and $Pe=4$, respectively.
They add no qualitatively new information beyond showing that the broken-droplet regime is reached at much smaller $g$.

\section{Persistence of the droplet velocity}
\label{app:vicsek.memory}

The collapse of Fig.~\ref{fig:vicsek.collapse} tests the persistence time of the droplet through its MSD.
A more direct test compares the autocorrelation of the droplet velocity with that of the particle polarization.
Since the instantaneous velocity of the centroid is dominated by its fluctuations, we use the displacement over a window $T_v=1224$, $\VV(t)=[\XX(t+T_v)-\XX(t)]/T_v$.
If the droplet velocity follows the particle polarization, $\VV(t)=\lambda v_a\PP(t)$ by Eq.~\eqref{eq:V.coh}, its autocorrelation is
\begin{equation}
    \avg{\VV(t+s)\cdot\VV(t)} = |\VV_d|^2\,C_{PP}'(s) + \frac{(\lambda v_a)^2}{\Np}\,e^{-D_r s},
    \label{eq:app.vv}
\end{equation}
averaged over the same window.
The first term is the contribution of the coherent polarization, and the second that of the incoherent part, which decays over $D_r^{-1}$.

\begin{figure*}[htbp]
    \centering
    \subfloat[]{\includegraphics[width=0.48\linewidth]{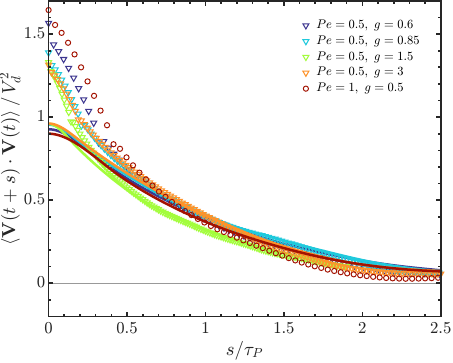}\label{fig:app.vicsek.memory.vv}}
    \hfill
    \subfloat[]{\includegraphics[width=0.48\linewidth]{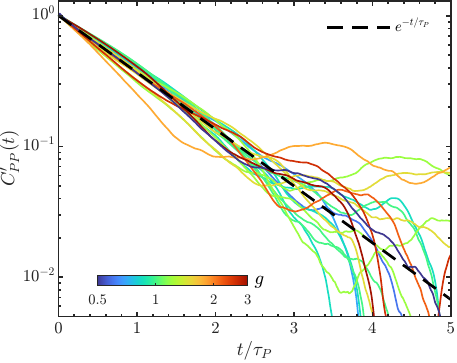}\label{fig:app.vicsek.memory.cpp}}
    \caption{
        (a) Autocorrelation of the droplet velocity, measured from the centroid displacement over a window $T_v=1224$ (symbols), and prediction of Eq.~\eqref{eq:app.vv} from the particle polarization, averaged over the same window (lines), for selected runs.
        (b) Coherent polarization autocorrelation $C_{PP}'$ as a function of $t/\tau_P$ for the runs of Fig.~\ref{fig:vicsek.collapse}; the color indicates $g$.
        The dashed line is $e^{-t/\tau_P}$.
    }
    \label{fig:app.vicsek.memory}
\end{figure*}

Fig.~\ref{fig:app.vicsek.memory.vv} compares the measured autocorrelation with Eq.~\eqref{eq:app.vv}, in which nothing is fitted.
For $s\gtrsim0.5\,\tau_P$ the droplet velocity decorrelates as the particle polarization does.
At shorter times the droplet velocity carries an additional contribution, which decays over a fraction of $\tau_P$ and corresponds to the excess of the MSD over the ABP curve at $\Delta t\lesssim0.3\,\tau_P$ in Fig.~\ref{fig:vicsek.collapse}.
Its origin is not identified here.
Fig.~\ref{fig:app.vicsek.memory.cpp} shows that $C_{PP}'$ decays close to exponentially, $C_{PP}'\simeq e^{-t/\tau_P}$, for the runs of Fig.~\ref{fig:vicsek.collapse}, so that a single persistence time describes the droplet.

\section{Propulsion speed and direction of the droplet}
\label{app:abp.flock}

By Eq.~\eqref{eq:V.coh}, the droplet moves with speed $\lambda v_a|\PP|$ along the direction $\theta$ of $\PP$.
The incoherent part of $\PP$ decorrelates within $D_r^{-1}$.
To remove it we average $\PP$ over a time $0.05\,\tau_P$, longer than $D_r^{-1}$ and much shorter than $\tau_P$, and call the result $\bar{\PP}$.

\begin{figure*}[htbp]
    \centering
    \subfloat[]{\includegraphics[width=0.48\linewidth]{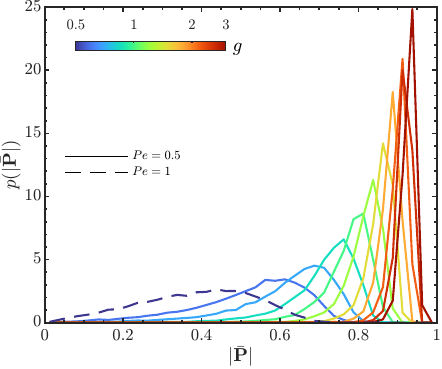}\label{fig:app.speed}}
    \hfill
    \subfloat[]{\includegraphics[width=0.48\linewidth]{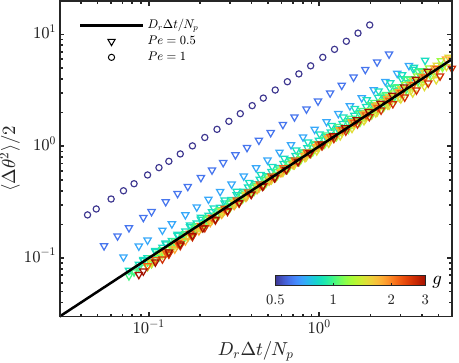}\label{fig:app.angle}}
    \caption{
        (a) Distribution of the magnitude of the averaged polarization $\bar{\PP}$, which sets the droplet speed $\lambda v_a|\bar{\PP}|$, for one run per value of $g$.
        Solid lines $Pe=0.5$, dashed line $Pe=1$.
        (b) Mean square angular displacement of $\bar{\PP}$ (symbols) for the runs of Fig.~\ref{fig:vicsek.collapse}, shown for lag times longer than twice the averaging window.
        The line is Eq.~\eqref{eq:app.flock.theta}.
        The color indicates $g$.
    }
    \label{fig:app.abp.flock}
\end{figure*}

Fig.~\ref{fig:app.speed} shows the distribution of $|\bar{\PP}|$.
For $g\gtrsim1$ it is narrow, so the droplet moves at nearly constant speed.
Close to the flocking transition it is broad and extends to zero.

The direction follows from Eq.~\eqref{eq:brown.r.dim}.
The Vicsek torque of Eq.~\eqref{eq:torque.vicsek} is antisymmetric in $i$ and $j$, so it cancels in the sum over particles.
The mean orientation $\bar\theta=\Np^{-1}\sum_i\theta_i$ then obeys $d\bar\theta/dt=\Np^{-1}\sum_i\sqrt{2D_r}\,\xi_{r,i}(t)$, with $\xi_{r,i}$ the rotational noise of particle $i$, and diffuses with $D_r/\Np$ whatever the degree of order.
In an ordered flock the direction of $\PP$ stays close to $\bar\theta$, so that
\begin{equation}
    \avg{\Delta\theta^2} = \frac{2D_r}{\Np}\,\Delta t,
    \label{eq:app.flock.theta}
\end{equation}
and, for constant $|\PP|$, $C_{PP}'(t)=e^{-D_rt/\Np}$ and $\tau_P=\Np/D_r$.
Fig.~\ref{fig:app.angle} compares the angular displacement of $\bar{\PP}$ with Eq.~\eqref{eq:app.flock.theta}, with nothing fitted.
For $g\gtrsim1$ the points follow the line.
The droplet is then an ABP with speed $\lambda v_a|\bar{\PP}|$ and rotational diffusivity $D_r/\Np$.
Close to the transition the orientations are spread, the direction of $\PP$ is no longer tied to $\bar\theta$, and it decorrelates faster.
The polarization still decays over $\tau_P$ (Fig.~\ref{fig:app.vicsek.memory.cpp}), so the droplet moves persistently, but its speed and direction do not follow an ABP.

\bibliographystyle{apsrev4-2}
\bibliography{references}

\end{document}